\pdfoutput=1
\documentclass[pdflatex,sn-nature]{sn-jnl}
\setcitestyle{super,open={},close={},comma}

\usepackage[utf8]{inputenc}
\usepackage[T1]{fontenc}
\usepackage{amsmath,amssymb,graphicx,booktabs,array,tabularx,xcolor,colortbl}
\definecolor{stageblue}{HTML}{EBF3FA}
\usepackage{float,longtable,needspace}
\newcommand{\SIpart}[2]{\par\Needspace{7\baselineskip}\addvspace{12pt}%
  \pdfbookmark[0]{#2}{#1}\noindent{\fontsize{14}{18}\selectfont\bfseries #2\par}\nobreak\vspace{4pt}}
\newcommand{\SInote}[2]{\par\Needspace{6\baselineskip}\addvspace{10pt}%
  \pdfbookmark[1]{#1\space #2}{note-#1}\noindent{\fontsize{12}{16}\selectfont\bfseries
  #1\quad #2\par}\nobreak\vspace{3pt}}
\newcommand{\SIsub}[2]{\par\Needspace{3.6\baselineskip}\addvspace{7pt}%
  \pdfbookmark[2]{#1\space #2}{sub-#1}\noindent{\fontsize{10.5}{14}\selectfont\bfseries
  #1\quad #2\par}\nobreak\vspace{2pt}}
\newcommand{\SIcaption}[3]{\pdfbookmark[1]{#1\space #2}{#3}%
  \noindent\textbf{#1\quad #2}\par\nobreak\smallskip}
\newcommand{\SItabnote}[1]{\par\smallskip{\footnotesize\noindent #1\par}}
\newcommand{\SItablefont}{\footnotesize}
\hypersetup{colorlinks=true,linkcolor=black,urlcolor=blue!60!black,citecolor=black}
\newcommand{\tabnote}[1]{\par\vspace{5pt}\noindent\parbox{\linewidth}{\raggedright\fontsize{8.0}{10.8}\selectfont #1}\par}
\unnumbered

\begin{document}

\title[Staged Crystal Generation]{Staged Crystal Generation for Structure Prediction and Bandgap-Guided Discovery}

\author[1]{\fnm{Jiaqi} \sur{Wan}}
\equalcont{These authors contributed equally to this work.}
\author[1]{\fnm{Zhennan} \sur{Zhang}}
\equalcont{These authors contributed equally to this work.}
\author[1]{\fnm{Haoting} \sur{Zhang}}
\author*[1]{\fnm{Junjie} \sur{Wang}}\email{wangjunjie@nju.edu.cn}
\author*[1]{\fnm{Jian} \sur{Sun}}\email{jiansun@nju.edu.cn}
\affil[1]{National Laboratory of Solid State Microstructures, School of Physics and Collaborative Innovation Center of Advanced Microstructures, Nanjing University, Nanjing 210093, China}

\abstract{Crystal structure prediction and property-guided materials discovery rely on generating plausible crystal candidates, yet chemical composition, lattice parameters, and atomic coordinates have distinct representations and conditional dependencies. Monolithic sequence models require large parameter counts and struggle to propagate structural conditions accurately across variables. Here we present StageCrystal, a staged framework decoupling crystal generation into conditionally linked composition, lattice, and fractional-coordinate modules connected by feature-wise linear modulation (FiLM) and cross-attention, enabling targeted single-module upgrades across tasks. Bottleneck analysis shows that lattice prediction is the primary factor limiting structure recovery; replacing the lattice head with conditional flow matching yields StageCrystal-Flow (68.10~M parameters, roughly one-third the size of 200~M-scale baselines), exceeding an 82\% 20-candidate match rate on MP-20 with markedly lower geometric error. For 3.0~eV wide-band-gap design, a 41.89~M configuration achieves a 6.3\% yield of stability-, novelty-, and first-principles-verified candidates.}

\maketitle

\section{Introduction}\label{sec:introduction}

Predicting periodic crystal structures from chemical composition is a central problem for understanding material properties and discovering new inorganic phases. A single composition can admit multiple locally stable polymorphs, and lattice parameters together with atomic arrangements govern both thermodynamic stability and physical functionality. As the number of atoms in the unit cell grows, the feasible configuration space expands rapidly. Conventional crystal structure prediction (CSP) approaches explore this landscape by proposing candidates, evaluating energies, and relaxing geometries\cite{oganov2019}. These methods include evolutionary algorithms\cite{uspex}, particle swarm optimization\cite{calypso}, ab initio random structure searching\cite{airss}, and differential-evolution searches for high-symmetry phases\cite{de}. Although machine-learning interatomic potentials and symmetry- or graph-guided search strategies have substantially accelerated exploration\cite{magus,magus2}, large-scale materials discovery still demands heavy computation\cite{merchant2023}. Generative models learn statistical regularities between composition and structure directly from known crystals, providing data-driven structural priors without exhaustive energy-landscape search.

Materials discovery also requires inverse design from desired target properties\cite{sanchez2018,zunger2018}. Whereas composition-conditioned CSP determines lattice geometries and atomic positions compatible with a fixed formula, property-guided generation must jointly propose compositions and structures conditioned on target functionalities\cite{mattergen}. A unified framework serving both tasks must capture the coupled relationships among composition, structure, and properties while adapting naturally to whichever quantities are known at inference.

Existing crystal generative models span two main paradigms: continuous-space models and autoregressive sequence models. Continuous-space approaches generate lattices and coordinates via variational autoencoders\cite{cdvae}, diffusion\cite{diff,mattergen,equicsp}, flow matching and stochastic interpolants\cite{flow,crystflow,omatg}, or periodic Bayesian flows\cite{crysbfn}. Recent extensions incorporate space-group and asymmetric-unit symmetry constraints\cite{diffcsppp,symmcd}, diffusion Transformers\cite{adit,crystaldit}, and energy-guided Siamese foundation models\cite{dao}. Autoregressive models instead sample serialized crystal representations token by token: CrystaLLM models Crystallographic Information File (CIF) text directly\cite{crystallm}, Mat2Seq introduces canonical invariant tokenization\cite{mat2}, CrystalFormer and CrystalAR incorporate space-group or Wyckoff-site information\cite{crystalformer,ar}, MatterGPT and Uni-3DAR explore multi-property inverse design and unified three-dimensional autoregressive modeling\cite{mattergpt,uni3dar}, FlowLLM pairs a language-model base distribution with flow matching\cite{flowllm}, and CGTransformer introduces periodic-graph topological ordering to improve sequence generation\cite{cg}. However, chemical composition, lattice parameters, and atomic fractional coordinates obey distinct mathematical forms (discrete categorical identities, low-dimensional continuous geometry, and periodic three-dimensional positions), and composition-conditioned CSP and property-guided design supply different known inputs at inference. Encoding all three heterogeneous variables into a single autoregressive sequence typically demands large parameter budgets and weakens conditional propagation from upstream composition, lattice, or property variables into downstream geometry. Exploring staged frameworks tailored to each variable type, with explicit cross-stage conditioning, is therefore important for improving both parameter efficiency and conditional controllability.

Alampara et al. observed in materials property prediction that language models effectively use elemental identities but underutilize atomic coordinates when target properties depend sensitively on geometry\cite{alam}. In crystal generation, composition forms a discrete element sequence, lattice parameters define unit-cell dimensions and angles, and fractional coordinates specify atomic positions inside the cell. Identical fractional coordinates correspond to completely different interatomic distances under different lattices. Decoupling composition, lattice, and fractional-coordinate prediction, while explicitly supplying composition and lattice conditions during coordinate generation, aligns the model architecture with physical dependencies.

Here we present StageCrystal, a staged crystal generation framework that orders composition generation, lattice prediction, and fractional-coordinate sampling along their conditional dependencies. Combining feature-wise linear modulation (FiLM) for lattice prediction with coordinate cross-attention, StageCrystal transmits structural and property conditions explicitly across stages and unifies composition-conditioned CSP and property-guided discovery through modular assembly. We evaluate CSP accuracy, post-relaxation fidelity, parameter scaling, stage-wise bottleneck attribution, and targeted flow-matching lattice upgrading on MP-20, assess 3.0~eV wide-band-gap inverse design under a fixed generation budget with exhaustive density functional theory (DFT) verification, and dissect lattice FiLM and coordinate cross-attention through controlled ablations.

\section{Results}\label{sec:results}

\subsection{Staged crystal generation framework}

\begin{figure}[H]
\centering
\includegraphics[width=\linewidth]{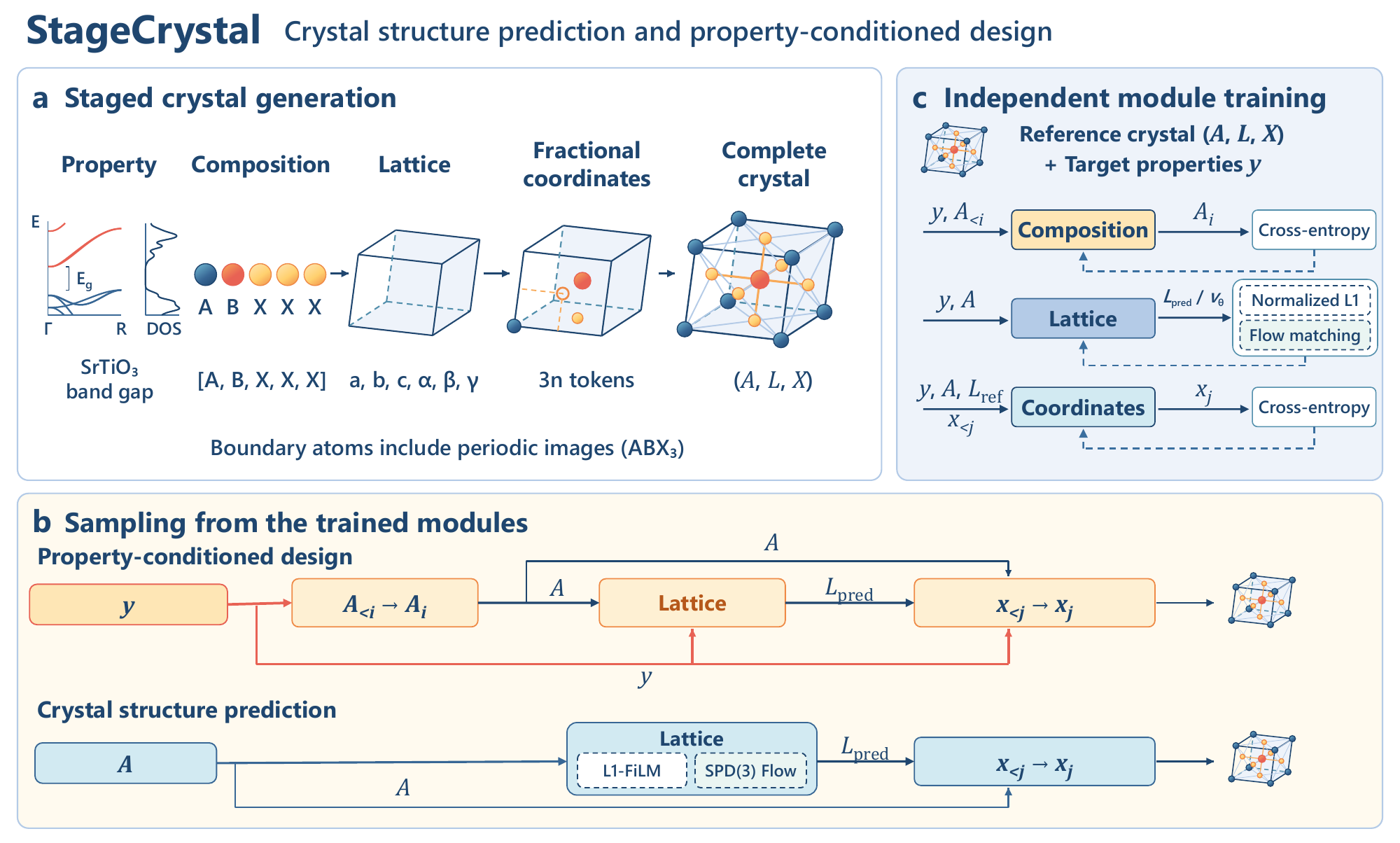}
\caption{\textbf{Staged crystal generation, inference sampling, and independent module training in StageCrystal.} \textbf{a}, $A$, $L$, and $X$ denote the unit-cell element sequence, six lattice parameters, and fractional coordinates, respectively, with optional target property $y$. \textbf{b}, Property-guided generation starts from $y$, whereas CSP starts from the given composition $A$; $A_{<i}\!\to\! A_i$ and $x_{<j}\!\to\! x_j$ denote autoregressive element and coordinate-bin sampling, reconstructing $n$ atomic positions after $3n$ steps. \textbf{c}, Modules train independently using $y$ when property labels are available; solid arrows indicate forward passes, dashed arrows indicate loss backpropagation, and the coordinate decoder conditions on $L_{\mathrm{ref}}$ during training and $L_{\mathrm{pred}}$ at inference. Paired dashed sub-boxes denote the swappable L1-FiLM regression and $\mathrm{SPD}(3)$ flow-matching lattice heads and their corresponding training objectives.}
\label{fig:framework}
\end{figure}

A periodic crystal is specified by its atomic species sequence $A=(A_1,\ldots,A_n)$, six lattice parameters $L=(a,b,c,\alpha,\beta,\gamma)$, and fractional coordinates $X\in[0,1)^{n\times3}$, where $n$ is the unit-cell atom count (Fig.~\ref{fig:framework}a). StageCrystal factorizes generation as $p(A,L,X\mid y)=p(A\mid y)\,p(L\mid A,y)\,p(X\mid A,L,y)$ across three independent modules: the composition module autoregressively generates element $A_i$ from $A_{<i}$ until an end-of-sequence token or atom-count cap is reached; the lattice module predicts $L_{\mathrm{pred}}$ conditioned on $A$; and the coordinate module reads $A$ and $L_{\mathrm{pred}}$ to predict the $j$-th discretized coordinate bin $x_j$ from $x_{<j}$, reconstructing $X$ after $3n$ steps. For property-guided generation, a target property $y$ (illustrated here with electronic band gap) is supplied as an additional conditioning input (Fig.~\ref{fig:framework}b).

\begin{figure}[H]
\centering
\includegraphics[width=\linewidth]{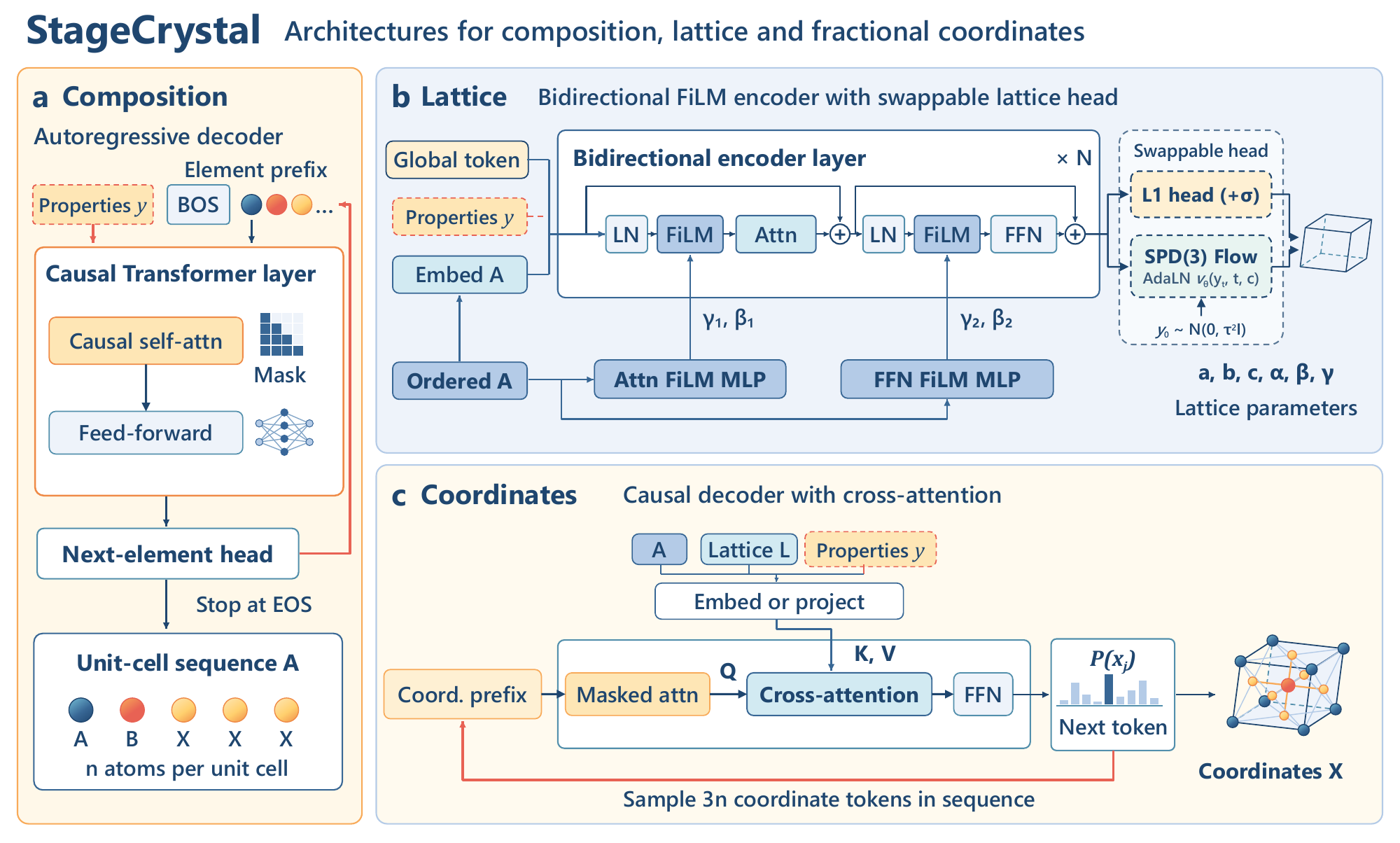}
\caption{\textbf{Architectures of the three StageCrystal generative modules and swappable lattice head.} \textbf{a}, The causal composition decoder predicts the next element from preceding elements (and optional property $y$) until an end-of-sequence marker or length cap is reached. \textbf{b}, The bidirectional lattice encoder stacks $N$ Transformer layers, each pairing two MLPs reading the ordered atomic-number sequence to generate FiLM scale ($\gamma$) and shift ($\beta$) coefficients for self-attention and feed-forward sublayers; the output head switches between global-token regression with Gaussian noise $\sigma$ and a conditional flow-matching velocity field $v_\theta(y_t,t,c)$ on log-Euclidean $\mathrm{SPD}(3)$ (integrating from prior $y_0\sim\mathcal{N}(0,\tau^2 I)$ to yield strictly positive-definite cells). \textbf{c}, The causal coordinate decoder queries concatenated composition, lattice, and optional property embeddings via cross-attention to predict the probability distribution over 100 discrete bins (histogram schematic). Dashed boxes denote optional property input $y$. Abbreviations: BOS/EOS, beginning/end of sequence; LN, layer normalization; Attn, self-attention; FFN, feed-forward network; AdaLN, adaptive layer normalization; Q/K/V, query/key/value.}
\label{fig:conditioning}
\end{figure}

In property-guided design, the composition module first samples element sequences conditioned on $y$ (Fig.~\ref{fig:conditioning}a), whereas composition-conditioned CSP starts directly at lattice prediction. To match the physical dependencies and geometry of each stage, the lattice module uses a bidirectional Transformer encoder\cite{transform} with FiLM layers that dynamically scale and shift features before every self-attention and feed-forward sublayer conditioned on chemical composition, paired with a swappable output-head interface (Fig.~\ref{fig:conditioning}b): it supports either a lightweight normalized L1 regression head with explicit Gaussian perturbation (used in the baseline StageCrystal and band-gap tasks) or direct replacement with a continuous conditional flow-matching head on the log-Euclidean symmetric positive-definite space $\mathrm{SPD}(3)$ (StageCrystal-Flow) to model multimodal, strictly positive-definite unit-cell metric tensors. The coordinate module uses a causal Transformer decoder that explicitly reads composition, predicted lattice, and optional property embeddings via cross-attention (Fig.~\ref{fig:conditioning}c; implementation details in Methods and architectural specifications in Supplementary Table~1).

All three modules are trained independently with separate parameters and task-matched losses (Fig.~\ref{fig:framework}c). During training, the composition and coordinate modules consume reference prefixes via teacher forcing, the coordinate module conditions on the reference lattice $L_{\mathrm{ref}}$, and the lattice module minimizes either normalized L1 regression error or conditional flow-matching mean squared error according to the chosen head. At inference, the coordinate module conditions on the given or generated composition together with $L_{\mathrm{pred}}$. Because the lattice and coordinate stages communicate strictly through the standard six-parameter lattice interface, upgrading the lattice generator does not require retraining the downstream coordinate decoder.

\subsection{Composition-conditioned crystal structure prediction}

We evaluate StageCrystal on the MP-20 benchmark for predicting crystal structures solely from known unit-cell compositions (splits, training, and evaluation protocols appear in Methods and Supplementary Notes~1--2). For each test crystal, the model receives only elemental species and atom counts, predicts the lattice, and samples fractional coordinates conditioned on composition and the predicted lattice; reference lattices and coordinates are used solely for evaluation (Table~\ref{tab:mp20}).

The lattice and coordinate modules are trained from scratch on MP-20 without space-group priors or external pretraining. For the 65.42~M baseline StageCrystal, single-candidate and 20-candidate evaluations share identical checkpoints with dropout disabled at inference, differing only in fixed sampling parameters: single-candidate evaluation reports both deterministic greedy decoding ($k=1$, $\sigma=0$) and low-perturbation sampling ($T=0.8$, $k=5$, $\sigma=0.05$), whereas 20-candidate evaluation defaults to validation-selected uniform perturbation ($T=1.5$, $k=10$, $\sigma=0.55$) to balance structural coverage and geometric accuracy (Supplementary Note~2.5 and Supplementary Table~2).

A test target counts as matched if at least one generated candidate matches the reference crystal under strict pymatgen \texttt{StructureMatcher} criteria. Match rate (MR) is the fraction of matched targets across the test set, and normalized root-mean-square displacement (RMSE) measures geometric deviation across matched targets (Methods).

On the 9,046 MP-20 test crystals (Table~\ref{tab:mp20}), the 65.42~M StageCrystal (roughly one-third the size of 200~M-scale autoregressive models) achieves 80.73\% MR@20 (RMSE 0.0816), outperforming 200~M-parameter CrystaLLM (73.97\%), Mat2Seq (75.30\%), and CGTransformer (ESG, 76.43\%) by 6.76, 5.43, and 4.30 percentage points, respectively. Under single-candidate evaluation, greedy decoding reaches 61.32\% MR@1 with an RMSE of 0.0510 (low-perturbation sampling: 61.01\%, RMSE 0.0526), comparable to Mat2Seq (61.30\%) and FlowMM (61.39\%). CrystalAR, which additionally receives ground-truth space groups, is listed separately in Table~\ref{tab:mp20}.

To examine sampling sensitivity without test-set leakage, we scanned sampling configurations across 2,000 stratified MP-20 validation crystals (Supplementary Note~2.5 and Supplementary Table~3). As lattice perturbation $\sigma$ rises from 0.15 to 0.55, validation MR@20 increases monotonically from 73.30\% to a peak of 80.75\% (RMSE 0.0797), declining to 78.70\% at $\sigma=0.70$ and 76.75\% at $\sigma=0.90$. Varying coordinate temperature or top-$k$ width near $\sigma=0.55$ keeps validation MR@20 stably within 80.10\%--80.75\%, and applying the locked configuration to the full test set reproduces this accuracy closely (80.73\%).

More importantly, isolating continuous lattice prediction behind an explicit perturbation scale $\sigma$ lets inference adapt the lattice exploration radius to unit-cell size at zero extra parameter, training, or candidate cost—fine geometric control that monolithic models entangling lattice and coordinate tokens in one discrete stream cannot easily expose. Stratifying the validation sweep by atom count reveals opposing optimal scales: compact cells ($n\le 10$) tolerate broad perturbations to cover competing polymorphs, whereas larger cells ($n>10$) have $3n$-token coordinate sequences more sensitive to cell distortion and favor tighter exploration radii. Locking a size-adaptive multi-scale $\sigma$ scheme within the identical 20-candidate budget on the validation set (denoted StageCrystal (multi-scale); Supplementary Note~2.5 and Supplementary Tables~2--3) and applying the exact same 65.42~M checkpoints to MP-20 lifts matched-hardware MR@20 from 80.36\% to 81.33\% while lowering RMSE@20 from 0.0823 to 0.0804, improving all four atom-count bins simultaneously (Supplementary Table~3). Repeated independent runs confirm the stability of this gain (Table~\ref{tab:mp20}, Supplementary Note~2.5, and Supplementary Table~10).

We further performed lightweight variable-cell relaxation with MatterSim\cite{ms} on the lowest-RMSE matched candidate for all 7,303 matched MP-20 targets (mean 3.04~s per structure). Overall, 89.17\% remain matched after relaxation, and among the core structures with pre-relaxation RMSE below 0.15 (81.6\% of matched targets), match retention reaches 99.19\%. Mean paired normalized RMSE drops by 30.51\% (0.0466 to 0.0324; median 0.0067), and the median unit-cell volume ratio $V/V_{\mathrm{target}}$ converges from 1.037 to 1.001, while unmatched cases concentrate near the pre-relaxation tolerance boundary (Supplementary Note~3.5 and Supplementary Table~4). Raw StageCrystal structures therefore lie close to realistic local energy minima and refine rapidly with seconds-scale machine-learning potentials; pairing with faster potentials or iteration-free relaxers could further compress post-processing cost\cite{hotpp,hotrelax}.

To characterize parameter scaling, we evaluated nine module combinations spanning 14.09--179.57~M parameters under identical protocols (Supplementary Note~3.6, Supplementary Table~5, and Supplementary Fig.~1). As shown in Fig.~\ref{fig:csp_flow}a, compressing to 25.78~M retains 79.88\% MR@20 (and even 14.09~M reaches 76.90\%, surpassing the 200~M autoregressive baselines), whereas scaling upward to 154.45--179.57~M plateaus at 80.3\%--80.6\% MR@20 (greedy MR@1 edging up to 61.88\%). Under MP-20's finite training size, simply scaling a unimodal lattice regression framework cannot overcome this $\sim$81\% ceiling.

\subsubsection{Stage-wise bottleneck attribution and flow-matching lattice upgrade}

\begin{figure}[H]
\centering
\includegraphics[width=\linewidth]{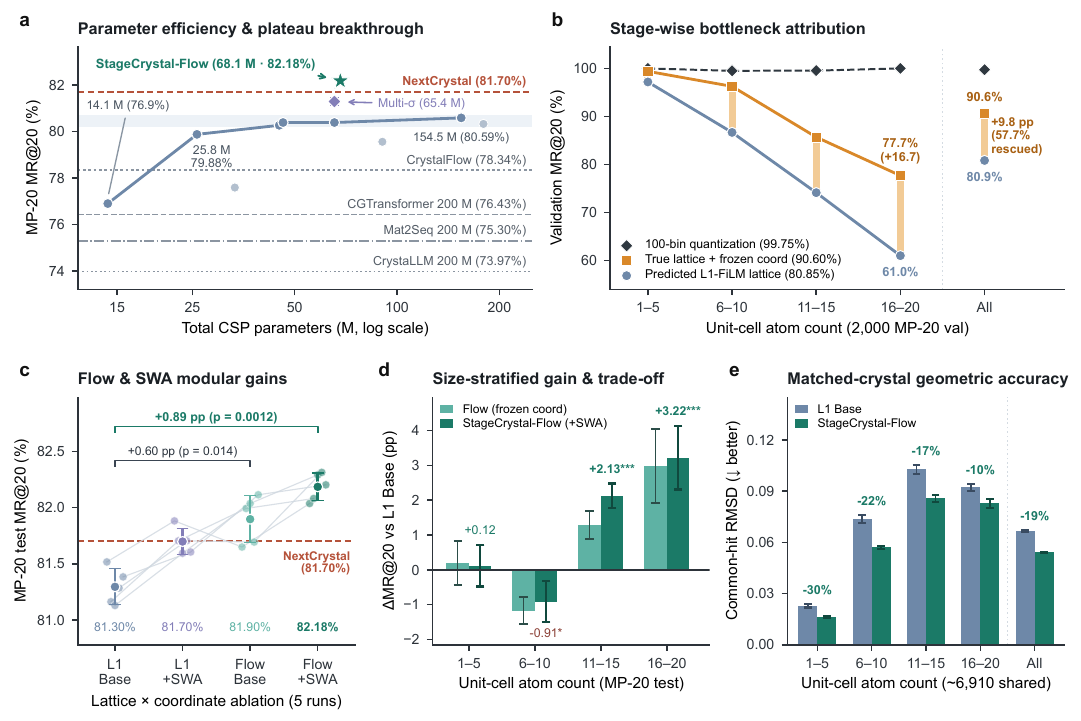}
\caption{\textbf{Parameter scaling, stage-wise bottleneck attribution, and flow-matching lattice upgrade on MP-20.} \textbf{a}, MP-20 test MR@20 scaling curve of StageCrystal across 14.09--179.57~M parameters (log-scale horizontal axis) compared with published baselines (horizontal dashed lines); upper highlighted points and error bars denote mean $\pm$ s.d.\ across $n=5$ independent runs for size-adaptive multi-scale sampling (Multi-$\sigma$) and the flow-matching single model (StageCrystal-Flow). \textbf{b}, Atom-count-stratified bottleneck attribution on 2,000 validation crystals comparing 100-bin quantization reconstruction, ground-truth lattices with frozen coordinates (20 candidates), and predicted-lattice baselines; the right-hand \texttt{All} summary marks the overall jump and fraction of failures rescued. \textbf{c}, Lattice-replacement and coordinate SWA ablation on all 9,046 MP-20 test crystals (\texttt{L1 Base}, multi-scale baseline; \texttt{Flow}, $\mathrm{SPD}(3)$ flow-matching lattice); dots show $n=5$ paired random-seed runs linked by gray lines, error bars denote mean $\pm$ s.d., brackets report two-sided paired $t$-test $p$ values, and the red dashed line marks NextCrystal. \textbf{d}, Size-stratified $\Delta\mathrm{MR@20}$ relative to \texttt{L1 Base} (mean $\pm$ s.d., $n=5$ paired runs; two-sided paired $t$-test: $^*p<0.05$, $^{***}p<0.001$) for frozen-coordinate flow replacement and combined SWA. \textbf{e}, Stratified normalized RMSD over the intersection of test crystals matched by both models per run ($\sim$6,910 shared crystals; mean $\pm$ s.d., $n=5$), with percentage reductions relative to \texttt{L1 Base} annotated above bars. Source data are provided as a Source Data file.}
\label{fig:csp_flow}
\end{figure}

To pinpoint the cause of this plateau, we exploited StageCrystal's explicit module boundaries to run controlled stage-wise diagnostics on the 2,000 stratified validation crystals (Supplementary Note~3.8 and Supplementary Table~9). As shown in Fig.~\ref{fig:csp_flow}b, quantizing ground-truth fractional coordinates into 100 discrete bins and reconstructing them under ground-truth lattices recovers 99.75\% of crystals (mean RMSE 0.0106), reaching 100.0\% on 16--20-atom cells and confirming negligible representation loss in the discrete coordinate vocabulary. In stark contrast, keeping the coordinate weights and sampling scheme completely frozen while replacing only the predicted lattice with the ground-truth lattice elevates validation MR@20 from 80.85\% to 90.60\%, rescuing 57.7\% of failures—and lifting 16--20-atom cells from 61.04\% to 77.70\% (with a matching jump under uniform sampling; Supplementary Table~9). Unimodal L1 regression with isotropic Gaussian noise thus struggles to capture coupled multimodal lattice geometries, making lattice prediction the primary bottleneck limiting structure recovery.

Guided by this attribution, we used StageCrystal's modular interface to replace the regression head of the bidirectional FiLM lattice encoder with a conditional flow-matching module on the log-Euclidean $\mathrm{SPD}(3)$ manifold, forming the 68.10~M single-model StageCrystal-Flow (Methods and Supplementary Notes~2.2 and~2.4--2.5). On validation crystals, the flow-matching lattice head raises the fraction of structures meeting strict cell-shape proximity from 65.02\% to 76.63\% and halves the median best lattice-angle error from $0.60^\circ$ to $0.31^\circ$ (Supplementary Note~3.8).

We then conducted a controlled ablation of lattice replacement and coordinate stochastic weight averaging (SWA) on the full MP-20 test set across five pre-registered paired random seeds (Supplementary Note~3.8 and Supplementary Table~10). As shown in Fig.~\ref{fig:csp_flow}c and Table~\ref{tab:mp20}, lattice upgrading and coordinate SWA yield two independent, nearly additive gains: even with the original coordinate weights completely frozen, swapping in the flow-matching lattice raises test MR@20 from $81.30\%\pm0.16\%$ to $81.90\%\pm0.21\%$ while slashing RMSE@20 from 0.0802 to 0.0674, with 100\% positive-definite metric tensors and slightly faster per-pass GPU generation than the regression model. Applying zero-retraining three-checkpoint SWA to the saved coordinate trajectory brings the single-model StageCrystal-Flow to $82.18\%\pm0.12\%$ MR@20 and $0.0669\pm0.0004$ RMSE@20—alongside a deterministic greedy MR@1 gain from 61.32\% to 62.26\% (RMSE 0.0472)—surpassing published composition-only models.

Stratifying test gains by unit-cell atom count (Fig.~\ref{fig:csp_flow}d) highlights both the geometric strength and size-dependent trade-off of flow matching: improvements concentrate in the hardest large-cell regimes, lifting 11--15- and 16--20-atom MR@20 by +2.13 and +3.22 percentage points (reaching 69.81\% across 11--20 atoms), alongside a modest $-0.91$-percentage-point trade-off in 6--10-atom cells where a tighter flow distribution trades some broad-radius polymorph coverage for higher precision. Leveraging modular interchangeability, combining 10 flow-matching lattices and 10 L1-FiLM lattices under the identical 20-candidate budget with a shared coordinate decoder (StageCrystal-Hybrid$^*$ in Table~\ref{tab:mp20}) retains both mid-cell coverage and large-cell accuracy, pushing MR@20 to 83.64\% (RMSE 0.0715) and confirming genuine complementarity between the two lattice generators (alternative lattice architectures and complementarity analysis appear in Supplementary Note~3.8 and Supplementary Table~11). Finally, to rule out composition-shift artifacts in overall RMSE, we directly compared paired normalized RMSD on the $\sim$6,910 test crystals matched by both models in each run (Fig.~\ref{fig:csp_flow}e): StageCrystal-Flow reduces geometric error by 10\%--30\% across all four size bins (overall 0.0667 to 0.0542, a 18.8\% reduction), and all relative gains persist under an additional SMACT composition-validity sensitivity mask (Supplementary Table~10).

\subsubsection{Ablation of composition-conditioned lattice modulation on MP-20}

Table~\ref{tab:film} isolates the role of composition-conditioned FiLM in the baseline MP-20 lattice encoder. Removing FiLM layers and retraining the lattice encoder from scratch for 200 epochs under identical data and optimization settings—paired with the exact same coordinate decoder—reduces greedy MR@1 from 61.32\% to 59.46\% (RMSE 0.0510 to 0.0514) and low-perturbation MR@1 from 61.01\% to 59.15\% (RMSE 0.0526 to 0.0536), confirming improved deterministic lattice prediction even at $\sigma=0$. Across 20 candidates at matched perturbation ($\sigma=0.55$), FiLM raises MR@20 from 72.54\% to 80.73\%; even after tuning perturbation strength independently on validation crystals for StageCrystal (w/o FiLM) to its optimum ($\sigma=1.30$, Supplementary Table~3), test MR@20 reaches only 76.40\% (RMSE 0.0751), trailing the full model by 4.33 percentage points (Table~\ref{tab:film}).

\subsection{Band-gap-guided candidate discovery}

Following MatterGen's conditional generation, screening, and first-principles verification protocol\cite{mattergen}, we next test inverse design targeting a 3.0~eV wide electronic band gap relevant to optoelectronic semiconductors\cite{wbg}. Unlike composition-conditioned CSP, inverse design must jointly generate chemical compositions and undergo variable-cell relaxation to assess stability, novelty, and electronic structure; leveraging task-tailored module selection, we pair the lightweight L1-FiLM lattice predictor—which explicitly ingests the target property token—with the composition and coordinate modules. All three modules (totaling 41.89~M parameters, slightly smaller than MatterGen's 47~M; Supplementary Table~1) train from scratch on the 38,950 band-gap-labeled crystals in Alex-MP-20, of which only 2.97\% lie within $[2.75,3.25]$~eV (Supplementary Note~1.4). This strongly skewed long-tail distribution makes the wide-band-gap window a sparse-data regime that directly tests whether the model captures property--structure relationships from limited positive examples. Conditioned on 3.0~eV, we sequentially generate composition, lattice, and fractional coordinates across 1,000 initial structures (Supplementary Note~2.6 and Supplementary Table~2) and compute DFT band gaps for structurally screened candidates.

Candidates are relaxed and scored with MatterSim\cite{ms}, then screened under the public MatterGen workflow\cite{mattergen} against the public Alex-MP reference phase diagram and structure library (\texttt{reference\_MP2020correction}, 845,997 structures with MP2020-corrected energies\cite{mpcorr}) for being simultaneously stable ($E_{\mathrm{hull}}\le 0.1$~eV/atom), unique, and novel (SUN; Supplementary Note~3.1).

Every SUN candidate undergoes static self-consistent and uniform-$k$-mesh non-self-consistent DFT calculations in VASP to verify whether its computed band gap falls within $[2.75,3.25]$~eV. After 845,997-structure deduplication and exhaustive VASP verification, the 41.89~M StageCrystal produces 176 SUN candidates (175 with valid DFT band gaps) per 1,000 generations, of which 63 hit the $[2.75,3.25]$~eV window (Fig.~\ref{fig:structures}a), giving a 6.3\% overall target yield (Table~\ref{tab:bandgap}).

\subsubsection{Novelty re-verification and representative candidates}

We further audited all 63 target candidates by reduced formula against the updated Materials Project (MP) database via the official MP API\cite{mp,mpapi} (version 2026.09.28, comprising 271,325 inorganic materials), covering all 466 MP reference structures across the 41 unique formulas. Comparison via pymatgen \texttt{StructureMatcher} confirms that 62 of 63 candidates (98.4\%) remain unmatched under primary tolerances ($\mathrm{ltol}=0.2$, $\mathrm{stol}=0.3$, $\mathrm{angle\_tol}=5^\circ$)—comprising 1 stoichiometry absent from MP and 51 structures unmatched even under looser tolerances ($0.3$, $0.5$, $10^\circ$), alongside 10 loose-only matches and 1 primary match—reinforcing the fixed-reference novelty assessment (query rules, tolerance definitions, and per-candidate records appear in Supplementary Note~3.3 and Supplementary Table~6). Figure~\ref{fig:structures}c showcases six primary-unmatched candidates with DFT band gaps in 2.90--3.10~eV spanning diverse coordination environments (selection criteria and database provenance in Supplementary Note~3.4). Among them, $\mathrm{Na_2AlFeO_4}$ is a stoichiometry absent from both MP and Alex-MP-20 within a known chemical system, while the other five are new polymorphs of known stoichiometries. Notably, the $\mathrm{Al\text{-}Fe\text{-}Na\text{-}O}$ system in the training set contains only the two bracketing stoichiometries $\mathrm{Na_4AlFe_3O_8}$ (2.36~eV) and $\mathrm{Na_4Al_3FeO_8}$ (3.42~eV); under the 3.0~eV target, StageCrystal spontaneously interpolated to the unseen 1:1 composition $\mathrm{Na_2AlFeO_4}$ ($P\bar{1}$, 3.068~eV)—a stoichiometry independently reported in metallurgical literature (Supplementary Note~3.4)—demonstrating cross-composition conditional interpolation alongside polymorph discovery.

\subsection{Effects of lattice modulation and coordinate cross-attention on band-gap discovery}

StageCrystal and StageCrystal (w/o FiLM) share identical composition and coordinate modules, with both lattice encoders reading element tokens and the target band gap while only the full model applies composition-driven FiLM layers. StageCrystal (w/o cross-attention) shares the full composition and lattice modules but removes decoder cross-attention, prepending composition, predicted lattice, and target band gap as a sequence prefix read via causal self-attention. All three variants generate 1,000 structures under identical SUN screening and acceptance criteria.

\begin{figure}[H]
\centering
\includegraphics[width=\linewidth]{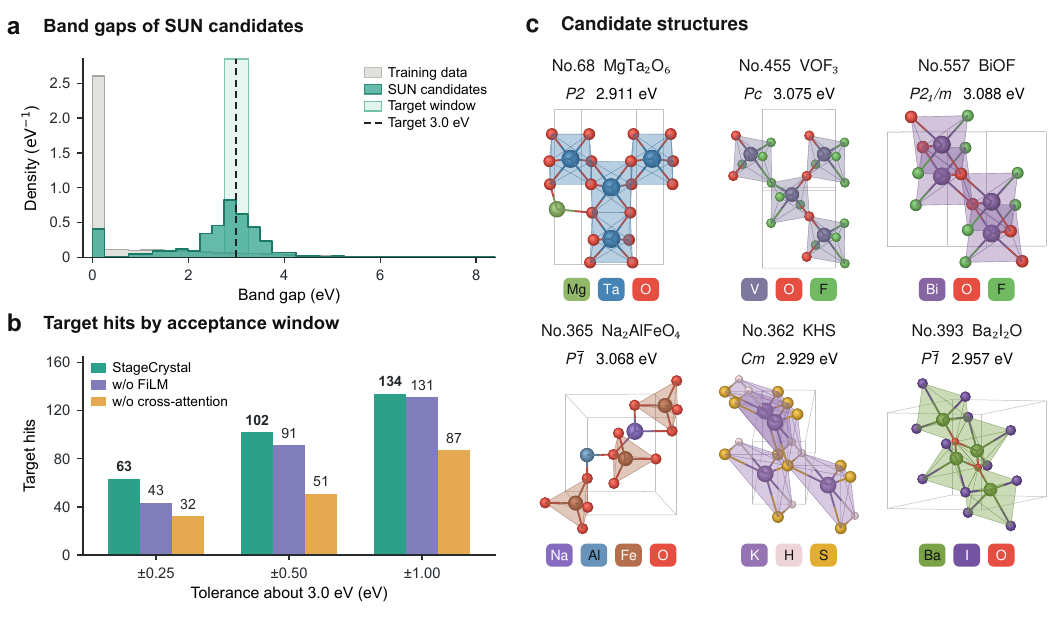}
\caption{\textbf{Band-gap distribution, multi-window hit comparison, and representative StageCrystal SUN candidates.} \textbf{a}, Band-gap probability density histograms (0.25~eV bin width) for valid full-model SUN candidates ($n=175$) and Alex-MP-20 training labels ($n=38{,}950$); the vertical dashed line marks 3.0~eV and the shaded box marks the $[2.75,3.25]$~eV acceptance window. \textbf{b}, VASP DFT-verified target hits per 1,000 generations across three acceptance tolerances ($\pm 0.25$, $\pm 0.50$, and $\pm 1.00$~eV) centered at 3.0~eV for all three model variants (Supplementary Table~7). \textbf{c}, Six representative primary-unmatched structures with DFT band gaps in 2.90--3.10~eV. Spheres denote atoms, colored tiles below each structure specify element colors, translucent polyhedra connect periodic coordination neighbors, and thin gray lines outline unit-cell boundaries; indices correspond to Supplementary Table~6, with Spglib space groups (0.10~\AA{} length and $5^\circ$ angle tolerances\cite{pymat,spg}) and DFT band gaps listed below each formula. Source data are provided as a Source Data file.}
\label{fig:structures}
\end{figure}

Enabling lattice FiLM raises target hits per 1,000 generations from 43 to 63, lifting the SUN rate from 16.1\% to 17.6\% (driven primarily by higher novelty) and the in-SUN target hit rate from 26.71\% to 35.80\% (Table~\ref{tab:bandgap}). As shown in Fig.~\ref{fig:structures}b, this advantage sharpens as the acceptance window narrows: within $3.0\pm1.0$~eV the two models yield 131 and 134 hits, whereas tightening to $\pm0.25$~eV widens the full model's lead to 20 candidates (Supplementary Fig.~2 and Supplementary Table~7). Layer-wise composition modulation thus improves targeting focus and novel yield inside narrow windows, consistent with cell dimensions and shapes better aligned to the local bonding geometry of wide-band-gap semiconductors.

Replacing coordinate cross-attention with prefix conditioning increases raw stability to 72.6\% but reduces uniqueness (75.1\% to 67.6\%) and novelty (48.8\% to 37.8\%), lowering the SUN rate to 11.7\% (117 structures, of which 32 or 27.35\% hit the target window). Cross-attention therefore nearly doubles verified wide-band-gap output relative to prefix concatenation (32 to 63) and leads across all three acceptance windows (Fig.~\ref{fig:structures}b). Together with the prefix variant's slightly higher stability but markedly lower uniqueness and novelty, sharing causal self-attention between conditioning tokens and long coordinate sequences appears to dilute conditioning constraints during autoregressive decoding and bias generation toward frequent training motifs, whereas persistent per-layer cross-attention maintains alignment with composition, lattice, and property targets while preserving broad novel coverage.

\section{Discussion}\label{sec:discussion}

StageCrystal organizes crystal generation along the conditional hierarchy of composition, lattice, and fractional coordinates, allowing composition-conditioned CSP and band-gap inverse design to share one unified framework, tailor module capacity to each task, and adopt distinct modeling tools suited to each variable's geometry. Trained from scratch on 27,136 MP-20 crystals, the 65.42~M baseline StageCrystal (roughly one-third the size of 200~M-scale autoregressive models) already exceeds 80\% 20-candidate coverage under uniform sampling and gains further at zero retraining cost through its explicit lattice perturbation knob; lightweight MatterSim relaxation confirms 99.19\% retention of core matches and rapid geometric convergence, showing that raw generated frameworks lie close to realistic local minima.

More fundamentally, staged decoupling enables transparent bottleneck diagnosis and targeted single-module iteration that are difficult to isolate inside monolithic black-box generators. Validation diagnostics separate two empirical regularities: 100-bin discrete coordinate quantization introduces virtually no geometric loss (99.75\% reconstruction), whereas lattice accuracy is the primary factor limiting structure hit rate in CSP tasks. Acting directly on this finding, we kept the discrete autoregressive coordinate decoder unchanged and upgraded only the continuous lattice head to conditional flow matching on log-Euclidean $\mathrm{SPD}(3)$. Controlled ablations confirm that even with frozen coordinate weights, upgrading the lattice alone delivers consistent large-cell gains and sharply lowers paired geometric error; combined with zero-retraining coordinate SWA, the 68.10~M single-model StageCrystal-Flow (still roughly one-third the size of 200~M baselines) reaches $82.18\%\pm0.12\%$ MR@20 and cuts common-hit RMSD by 18.8\%, outperforming published composition-only models while running slightly faster on GPU than the regression baseline.

At the same time, stratified diagnostics and supplementary ablations clarify current boundaries and open directions. StageCrystal-Flow excels on 11--20-atom cells but exhibits a slight trade-off on 6--10-atom cells relative to broad-perturbation regression; mixing both lattice heads under the identical 20-candidate budget with a shared coordinate decoder (StageCrystal-Hybrid$^*$ in Table~\ref{tab:mp20}) pushes MR@20 to 83.64\%, revealing genuine complementarity between tight flow distributions and broad Gaussian perturbations. By contrast, jointly training flow-matching and L1 heads atop one shared encoder suffered from conflicting early-stopping dynamics and failed to preserve small-cell coverage (Supplementary Note~3.8 and Supplementary Table~11). Unifying tight geometric precision with broad polymorph coverage inside a single conditional generator, and incorporating Wyckoff asymmetric-unit reduction and periodic 3D geometric biases to lower long-range generation difficulty on larger unit cells, represent promising directions for extending staged crystal generation.

Across MP-20 ablations and band-gap discovery, explicit cross-stage conditioning proves decisive: enabling lattice FiLM and coordinate cross-attention raises 3.0~eV target hits from 43 and 32 to 63, respectively. Exploiting modular task assembly, we pair $\mathrm{SPD}(3)$ flow matching for composition-only CSP with the compact 41.89~M property-conditioned L1-FiLM assembly for inverse design, validated by 845,997-structure deduplication, updated 2026 MP composition re-verification (62/63 novel under primary tolerances), and exhaustive VASP DFT calculations. Stability and novelty rates depend sensitively on hull thresholds and reference library size\cite{lemat}, and MP-20 CSP benchmarks vary in optional filters such as SMACT screening (Supplementary Table~10 confirms that relative gains remain unchanged under SMACT masking). Likewise, while our PBE(+$U$) setup\cite{pbe,dudarev1998} aligns with Materials Project training labels\cite{mp,jain2011} for high-throughput screening, semilocal functionals systematically underestimate solid-state band gaps\cite{borlido2019,grossmann2026}; candidates prioritized for synthesis therefore require screened hybrid-functional verification such as HSE06\cite{hse03,hse06} (potentially accelerated by equivariant machine-learning Hamiltonians\cite{hotham}) alongside phonon calculations to confirm dynamical stability. Overall, decoupling crystal generation by variable geometry and physical dependency with swappable modules provides a compact, reusable foundation for parameter-efficient and cross-task crystal generation.

\section{Methods}\label{sec:methods}

\subsection{Datasets and crystal representation}

CSP evaluations use MP-20\cite{cdvae}, whereas band-gap discovery trains on Alex-MP-20 constructed from Alexandria and the Materials Project\cite{mattergen,alex,alex2024,mp}. Element sequences $A=(A_1,\ldots,A_n)$ encode unit-cell atoms by atomic number. On MP-20, we adopt the official train/validation/test split (27,136/9,047/9,046) of DiffCSP and CrystaLLM\cite{diff,crystallm} and apply Niggli cell reduction without primitive-cell atom-count reduction so unit-cell atom counts remain exact. Atoms follow CGTransformer's periodic-graph ESG ordering\cite{cg}, applying the same permutation to species and fractional coordinates; a controlled ablation on the 45.01~M configuration confirms that ESG ordering improves both single-candidate and 20-candidate match rates while reducing RMSE relative to raw CIF ordering (Supplementary Note~3.7 and Supplementary Table~8). During coordinate training, a shared random periodic translation modulo 1 is applied with 50\% probability on MP-20 (retaining canonical origin-anchored geometries for the other 50\%) and to all samples in band-gap design.

Fractional coordinates $X$ are flattened in atom order with three consecutive components per atom. Each continuous component $u_j\in[0,1)$ is quantized into 100 uniform bins via $x_j=\lfloor 100u_j\rfloor$ and reconstructed at inference as $x_j/100$. Variable-length sequences are right-padded with PAD tokens masked in attention and loss calculations. Full data provenance, splits, canonicalization, and tokenization details appear in Supplementary Note~1.

\subsection{Chemical composition generation}

The composition module is a causal Transformer that predicts the next element token or end-of-sequence marker from preceding elements and the projected target property condition (Supplementary Note~2.1).

\subsection{Composition-conditioned lattice prediction}

FiLM provides a general mechanism for injecting conditioning signals into intermediate network representations: originally introduced by Perez et al.\ for visual reasoning\cite{film}, conditional scaling and shifting after layer normalization also underpins adaptive layer normalization in diffusion Transformers\cite{dit}, and NextCrystal applied FiLM to modulate features with predicted space groups when predicting Wyckoff letters\cite{next}. In StageCrystal, the lattice module is a bidirectional (non-causal) Transformer encoder conditioned directly on chemical composition, taking element tokens, a learnable global token, and an optional property token (enabled for band-gap design, disabled for CSP).

An ordered atomic-number sequence $A$ (padded or truncated to fixed length) feeds per-sublayer MLPs generating feature-wise scale $\gamma(A)$ and shift $\beta(A)$ coefficients. Before every self-attention and feed-forward sublayer, layer-normalized hidden states $H$ are modulated as
\begin{equation}
\widetilde{H}=\gamma(A)\odot\operatorname{LN}(H)+\beta(A).
\label{eq:film}
\end{equation}
Self-attention and feed-forward sublayers in each block use separate MLPs with identical structure and independent weights, and all tokens in a sublayer share the resulting coefficients. For the baseline regression variant, a two-layer regression head maps the final-layer global token directly to all six lattice parameters, with zero-mean Gaussian perturbation applied to element embeddings and enabled FiLM coefficients at inference.

To capture multimodal lattice distributions per composition while guaranteeing strictly positive-definite unit cells, StageCrystal-Flow hot-swaps the regression head atop a 9-layer width-384 bidirectional FiLM encoder with a conditional flow-matching velocity head on log-Euclidean $\mathrm{SPD}(3)$ (total 29.36~M parameters). Specifically, six lattice parameters $L=(a,b,c,\alpha,\beta,\gamma)$ map to the symmetric positive-definite metric tensor $G\in\mathrm{SPD}(3)$ with diagonal entries $(a^2,b^2,c^2)$ and off-diagonal entries $(ab\cos\gamma,ac\cos\beta,bc\cos\alpha)$, whose matrix logarithm $A=\log G$ flattens into the Frobenius-norm-preserving six-dimensional Voigt vector $v=(A_{11},A_{22},A_{33},\sqrt{2}A_{12},\sqrt{2}A_{13},\sqrt{2}A_{23})$ and is standardized component-wise using MP-20 training statistics as $y_1=(v-\mu)/s$ (maximum round-trip absolute error $3.81\times10^{-6}$ across all 27,136 training lattices). Concatenating the encoder's global token, masked mean, and masked max projections produces a 384-dimensional composition context $c$ feeding four AdaLN-Zero velocity MLP blocks $v_\theta(y_t,t,c)$\cite{dit}. Training minimizes straight-line conditional flow-matching mean squared error in standardized log-Euclidean metric space:
\begin{equation}
\mathcal{L}_{\mathrm{FM}}=\mathbb{E}_{t,y_0}\!\left[\left\|v_\theta\!\left((1-t)y_0+ty_1,\,t,\,c\right)-(y_1-y_0)\right\|_2^2\right],
\label{eq:fm}
\end{equation}
where $y_0\sim\mathcal{N}(0,I)$ and $t\sim\mathrm{LogitNormal}(0,1)$, reusing $R=8$ independent $(t,y_0)$ draws per encoder pass with 10\% unconditional composition dropout. At inference, each target runs the encoder once and integrates the probability-flow ODE from isotropic Gaussian priors $y_0=\tau\epsilon$ ($\epsilon\sim\mathcal{N}(0,I)$) for 32 steps (31 second-order Heun steps plus one Euler step; 63 velocity evaluations, no classifier-free guidance amplification), followed by unstandardization and matrix exponential $\exp(\log G)$ to recover strictly positive-definite $L_{\mathrm{pred}}$; single-candidate deterministic inference uses $y_0=0$ with greedy coordinate decoding (Supplementary Notes~2.2 and~2.5, Supplementary Tables~1--2).

\subsection{Conditioned fractional-coordinate generation}

The coordinate module is a causal Transformer decoder whose hidden states act as queries attending via cross-attention to key-value sequences formed from composition, lattice, and optional property conditions, autoregressively predicting the next discretized fractional-coordinate bin. After $3n$ steps, bins map back to $X$ and assemble with $A$ and $L_{\mathrm{pred}}$ into a crystal. The prefix ablation removes cross-attention and prepends identical condition tokens before the coordinate sequence for causal self-attention (Supplementary Note~2.3).

\subsection{Module training and assembly}

All modules train with independent weights, optimizers, and losses: the baseline lattice head minimizes mean L1 error over lengths normalized by 10~\AA{} and angles by $180^\circ$; the flow-matching head minimizes equation~(\ref{eq:fm}); composition and coordinate modules minimize masked next-token cross-entropy (MP-20 coordinate training adds periodic adjacent-bin label smoothing to reduce quantization boundary artifacts). Coordinate training uses teacher forcing with reference compositions and reference lattices $L_{\mathrm{ref}}$. All modules train with AdamW\cite{adam}, cosine annealing\cite{cos}, batch size 64, and random seed 2025.

On MP-20, baseline lattice and coordinate modules train from scratch for 200 epochs (initial learning rate $3\times10^{-4}$, 5\% linear warmup, cosine decay to $10^{-6}$, weight decay 0.02), using validation-selected checkpoints (lowest validation L1 for lattice; highest validation MR@20 for coordinates, epoch 170); the w/o FiLM ablation retrains identically without FiLM layers. The $\mathrm{SPD}(3)$ flow-matching lattice module trains from scratch on MP-20 for 70 epochs (initial learning rate $3\times10^{-4}$, 5\% warmup, weight decay 0.05, dropout 0.15, post-warmup EMA decay 0.997), selecting epoch 30 EMA via a cell-shape coverage proxy on the 2,000 validation crystals. In the final single-model StageCrystal-Flow, coordinate weights are not retrained; instead, three saved checkpoints from the original coordinate trajectory (epochs 100, 140, and 170) are equally averaged in FP64 (stochastic weight averaging, SWA) into one inference checkpoint. For band-gap design, composition, lattice, and coordinate modules train from scratch for 500, 200, and 300 epochs (initial learning rate $10^{-3}$, no warmup, final-epoch checkpoints). All three band-gap variants share the composition checkpoint, pairing w/o FiLM and prefix ablations with the respective unchanged modules. Complete optimization details, environments, hyperparameters, and pseudocode appear in Supplementary Notes~2.4 and~2.7, Supplementary Table~12, and Supplementary Algorithms~1--2.

\subsection{Structure matching and band-gap evaluation}

On MP-20, baseline L1-FiLM single-candidate and 20-candidate evaluations share identical checkpoints with dropout disabled: single-candidate inference reports greedy decoding ($T=0.1$, $k=1$, $\sigma=0$) and low-perturbation sampling ($T=0.8$, $k=5$, $\sigma=0.05$); 20-candidate inference supports both validation-locked uniform sampling ($T=1.5$, $k=10$, $\sigma=0.55$) and size-adaptive multi-scale $\sigma$ scheduling (Supplementary Note~2.5 and Supplementary Tables~2--3). StageCrystal-Flow uses a validation-locked, size-adaptive prior-scale ladder ($n\le 10$: $\tau\in\{0.5,0.9,1.2,1.5,1.8\}$ allocated $1/3/6/6/4$; $n>10$: $\tau\in\{0.5,0.8,1.0,1.2,1.4\}$ allocated $2/5/7/4/2$, paired with the identical multi-scale coordinate $(T,k)$ schedule) over 20 candidates per target, with deterministic $y_0=0$ plus greedy decoding for MR@1. StageCrystal-Hybrid proposes 10 flow-matching lattices and 10 L1-FiLM lattices under the same 20-candidate budget sharing the SWA coordinate decoder. To verify statistical robustness of flow matching and SWA, all test ablations ran five pre-registered paired random seeds independently after freezing weights and sampling settings—computing strict $K=20$ metrics per run without cross-run pooling—and report five-run means, standard deviations, paired $t$-tests, and crystal-level tests (Supplementary Note~3.8 and Supplementary Table~10).

CSP matching enforces strict geometric validity (cell volume $>0.1~\text{\AA}^3$, minimum periodic interatomic distance $\ge 0.5~\text{\AA}$) followed by pymatgen \texttt{StructureMatcher}\cite{pymat} ($\mathrm{ltol}=0.3$, $\mathrm{stol}=0.5$, $\mathrm{angle\_tol}=10^\circ$, $\mathrm{allow\_subset}=\mathrm{False}$), where $\mathrm{stol}$ scales by $(V/n)^{1/3}$. Because compositions are fixed by test inputs, primary evaluation applies no extra SMACT composition filter; to account for protocol variations across literature (such as DiffCSP's default filtering and OMatG's dual reporting), Supplementary Table~10 additionally reports full SMACT-masked sensitivity results. A target matches if at least one candidate matches; Tables~\ref{tab:mp20} and~\ref{tab:film} average the minimum normalized RMS displacement over matched targets. To avoid matched-set shift effects, we additionally compute paired normalized RMSD over the intersection of crystals matched by both models (Fig.~\ref{fig:csp_flow}e and Supplementary Table~10).

For band-gap discovery, each configuration samples 1,000 structures at $y=3.0$~eV (Supplementary Note~2.6 and Supplementary Table~2), relaxed and scored with MatterSim\cite{ms}, FIRE\cite{fire}, and ASE\cite{ase}, and screened for SUN under the public MatterGen protocol\cite{mattergen} against \texttt{reference\_MP2020correction} (845,997 structures, MP2020-corrected energies\cite{mpcorr}, $E_{\mathrm{hull}}\le 0.1$~eV/atom; Supplementary Note~3.1). Every SUN candidate is evaluated in VASP\cite{vasp} via atomate2\cite{at2} using PAW pseudopotentials\cite{paw,vasppaw} and Materials Project-consistent PBE(+$U$)\cite{pbe,dudarev1998,jain2011} static and uniform-$k$-mesh non-self-consistent calculations, extracting band gaps from converged non-self-consistent total densities of states (falling back to static runs if unavailable; Supplementary Note~3.2). SUN candidates with DFT band gaps in $[2.75,3.25]$~eV count as target hits; S, U, N, SUN, and overall target yield divide by 1,000 initial generations, whereas in-SUN hit rate divides by total SUN candidates. Post-hoc novelty re-verification queries the updated MP database\cite{mp,mpapi} (version 2026.09.28, 271,325 inorganic materials) using primary tolerances $(0.2,0.3,5^\circ)$ (Supplementary Note~3.3).

\section*{Data Availability}
MP-20 benchmark splits are obtained from the public DiffCSP and CrystaLLM data releases\cite{diff,crystallm}. The Alex-MP-20 training set and public Alex-MP fixed reference library (\texttt{reference\_MP2020correction}, 845,997 structures with MP2020-corrected DFT energies\cite{mpcorr}) are obtained from the public MatterGen release\cite{mattergen}. Post-hoc novelty verification queries the Materials Project database\cite{mp,mpapi} (version 2026.09.28, 271,325 inorganic materials; queried 10 November 2026, \url{https://materialsproject.org}). Trained checkpoints, generated crystal structures, DFT verification records for the 63 target wide-band-gap candidates, and source data for all main and supplementary figures will be archived on Zenodo (\url{https://doi.org/10.5281/zenodo.XXXXXXX}, placeholder to be replaced upon publication). Complete candidate summaries, ablation scans, bottleneck diagnostics, paired inference statistics, and scaling results are provided in Supplementary Tables~1--12.

\section*{Code Availability}
The complete StageCrystal training, generation, and evaluation codebase (covering composition-conditioned MP-20 CSP and 3.0~eV band-gap-guided inverse design) is hosted at \url{https://github.com/Ky0Price/StageCrystal} and its release version will be archived on Zenodo (\url{https://doi.org/10.5281/zenodo.XXXXXXX}, placeholder to be replaced upon publication); license terms are provided in the repository's \texttt{LICENSE} file.

\bibliography{references}

\begin{thebibliography}{10}
\expandafter\ifx\csname url\endcsname\relax
  \def\url#1{\burl{#1}}\fi
\expandafter\ifx\csname urlprefix\endcsname\relax\def\urlprefix{URL }\fi
\providecommand{\bibinfo}[2]{#2}
\providecommand{\eprint}[2][]{\url{#2}}
\providecommand{\doi}[1]{\url{https://doi.org/#1}}
\bibcommenthead

\bibitem{oganov2019}
\bibinfo{author}{Oganov, A.~R.}, \bibinfo{author}{Pickard, C.~J.},
  \bibinfo{author}{Zhu, Q.} \& \bibinfo{author}{Needs, R.~J.}
\newblock \bibinfo{title}{{Structure prediction drives materials discovery}}.
\newblock \emph{\bibinfo{journal}{Nat. Rev. Mater.}}
  \textbf{\bibinfo{volume}{4}}, \bibinfo{pages}{331--348}
  (\bibinfo{year}{2019}).
\newblock \urlprefix\url{https://doi.org/10.1038/s41578-019-0101-8}.

\bibitem{uspex}
\bibinfo{author}{Oganov, A.~R.} \& \bibinfo{author}{Glass, C.~W.}
\newblock \bibinfo{title}{{Crystal structure prediction using ab initio
  evolutionary techniques: Principles and applications}}.
\newblock \emph{\bibinfo{journal}{J. Chem. Phys.}}
  \textbf{\bibinfo{volume}{124}}, \bibinfo{pages}{244704}
  (\bibinfo{year}{2006}).
\newblock \urlprefix\url{https://doi.org/10.1063/1.2210932}.

\bibitem{calypso}
\bibinfo{author}{Wang, Y.~C.}, \bibinfo{author}{Lv, J.}, \bibinfo{author}{Zhu,
  L.} \& \bibinfo{author}{Ma, Y.~M.}
\newblock \bibinfo{title}{{CALYPSO: A method for crystal structure
  prediction}}.
\newblock \emph{\bibinfo{journal}{Comput. Phys. Commun.}}
  \textbf{\bibinfo{volume}{183}}, \bibinfo{pages}{2063--2070}
  (\bibinfo{year}{2012}).
\newblock \urlprefix\url{https://doi.org/10.1016/j.cpc.2012.05.008}.

\bibitem{airss}
\bibinfo{author}{Pickard, C.~J.} \& \bibinfo{author}{Needs, R.~J.}
\newblock \bibinfo{title}{{Ab initio random structure searching}}.
\newblock \emph{\bibinfo{journal}{J. Phys.: Condens. Matter}}
  \textbf{\bibinfo{volume}{23}}, \bibinfo{pages}{053201}
  (\bibinfo{year}{2011}).
\newblock \urlprefix\url{https://doi.org/10.1088/0953-8984/23/5/053201}.

\bibitem{de}
\bibinfo{author}{Yang, W.~H.}, \bibinfo{author}{Dilanga~Siriwardane, E.~M.},
  \bibinfo{author}{Dong, R.~Z.}, \bibinfo{author}{Li, Y.~X.} \&
  \bibinfo{author}{Hu, J.~J.}
\newblock \bibinfo{title}{{Crystal structure prediction of materials with high
  symmetry using differential evolution}}.
\newblock \emph{\bibinfo{journal}{J. Phys.: Condens. Matter}}
  \textbf{\bibinfo{volume}{33}}, \bibinfo{pages}{455902}
  (\bibinfo{year}{2021}).
\newblock \urlprefix\url{https://doi.org/10.1088/1361-648X/ac1d6c}.

\bibitem{magus}
\bibinfo{author}{Wang, J.} \emph{et~al.}
\newblock \bibinfo{title}{{MAGUS: machine learning and graph theory assisted
  universal structure searcher}}.
\newblock \emph{\bibinfo{journal}{Natl. Sci. Rev.}}
  \textbf{\bibinfo{volume}{10}}, \bibinfo{pages}{nwad128}
  (\bibinfo{year}{2023}).
\newblock \urlprefix\url{https://doi.org/10.1093/nsr/nwad128}.

\bibitem{magus2}
\bibinfo{author}{Han, Y.} \emph{et~al.}
\newblock \bibinfo{title}{{Efficient crystal structure prediction based on the
  symmetry principle}}.
\newblock \emph{\bibinfo{journal}{Nat. Comput. Sci.}}
  \textbf{\bibinfo{volume}{5}}, \bibinfo{pages}{255--267}
  (\bibinfo{year}{2025}).
\newblock \urlprefix\url{https://doi.org/10.1038/s43588-025-00775-z}.

\bibitem{merchant2023}
\bibinfo{author}{Merchant, A.} \emph{et~al.}
\newblock \bibinfo{title}{{Scaling deep learning for materials discovery}}.
\newblock \emph{\bibinfo{journal}{Nature}} \textbf{\bibinfo{volume}{624}},
  \bibinfo{pages}{80--85} (\bibinfo{year}{2023}).
\newblock \urlprefix\url{https://doi.org/10.1038/s41586-023-06735-9}.

\bibitem{sanchez2018}
\bibinfo{author}{Sánchez-Lengeling, B.} \& \bibinfo{author}{Aspuru-Guzik, A.}
\newblock \bibinfo{title}{{Inverse molecular design using machine learning:
  Generative models for matter engineering}}.
\newblock \emph{\bibinfo{journal}{Science}} \textbf{\bibinfo{volume}{361}},
  \bibinfo{pages}{360--365} (\bibinfo{year}{2018}).
\newblock \urlprefix\url{https://doi.org/10.1126/science.aat2663}.

\bibitem{zunger2018}
\bibinfo{author}{Zunger, A.}
\newblock \bibinfo{title}{{Inverse design in search of materials with target
  functionalities}}.
\newblock \emph{\bibinfo{journal}{Nat. Rev. Chem.}}
  \textbf{\bibinfo{volume}{2}}, \bibinfo{pages}{0121} (\bibinfo{year}{2018}).
\newblock \urlprefix\url{https://doi.org/10.1038/s41570-018-0121}.

\bibitem{mattergen}
\bibinfo{author}{Zeni, C.} \emph{et~al.}
\newblock \bibinfo{title}{{A generative model for inorganic materials design}}.
\newblock \emph{\bibinfo{journal}{Nature}} \textbf{\bibinfo{volume}{639}},
  \bibinfo{pages}{624--632} (\bibinfo{year}{2025}).
\newblock \urlprefix\url{https://doi.org/10.1038/s41586-025-08628-5}.

\bibitem{cdvae}
\bibinfo{author}{Xie, T.}, \bibinfo{author}{Fu, X.}, \bibinfo{author}{Ganea,
  O.-E.}, \bibinfo{author}{Barzilay, R.} \& \bibinfo{author}{Jaakkola, T.}
  \emph{\bibinfo{title}{{Crystal Diffusion Variational Autoencoder for Periodic
  Material Generation}}}.
\newblock \emph{\bibinfo{booktitle}{International Conference on Learning
  Representations}} (\bibinfo{year}{2022}).
\newblock \urlprefix\url{https://openreview.net/forum?id=03RLpj-tc\_}.

\bibitem{diff}
\bibinfo{author}{Jiao, R.} \emph{et~al.} \emph{\bibinfo{title}{{Crystal
  Structure Prediction by Joint Equivariant Diffusion}}}.
\newblock \emph{\bibinfo{booktitle}{Adv. Neural Inf. Process. Syst.}},
  Vol.~\bibinfo{volume}{36}, \bibinfo{pages}{17464--17497}
  (\bibinfo{year}{2023}).
\newblock
  \urlprefix\url{https://proceedings.neurips.cc/paper\_files/paper/2023/hash/38b787fc530d0b31825827e2cc306656-Abstract-Conference.html}.

\bibitem{equicsp}
\bibinfo{author}{Lin, P.} \emph{et~al.} \emph{\bibinfo{title}{{Equivariant
  Diffusion for Crystal Structure Prediction}}}.
\newblock \emph{\bibinfo{booktitle}{Proc. 41st Int. Conf. Mach. Learn.}}, Vol.
  \bibinfo{volume}{235} of \emph{\bibinfo{series}{Proceedings of Machine
  Learning Research}}, \bibinfo{pages}{29890--29913} (\bibinfo{year}{2024}).
\newblock \urlprefix\url{https://proceedings.mlr.press/v235/lin24b.html}.

\bibitem{flow}
\bibinfo{author}{Miller, B.~K.}, \bibinfo{author}{Chen, R. T.~Q.},
  \bibinfo{author}{Sriram, A.} \& \bibinfo{author}{Wood, B.~M.}
  \emph{\bibinfo{title}{{FlowMM: Generating Materials with Riemannian Flow
  Matching}}}.
\newblock \emph{\bibinfo{booktitle}{Proc. 41st Int. Conf. Mach. Learn.}}, Vol.
  \bibinfo{volume}{235} of \emph{\bibinfo{series}{Proceedings of Machine
  Learning Research}}, \bibinfo{pages}{35664--35686} (\bibinfo{year}{2024}).
\newblock \urlprefix\url{https://proceedings.mlr.press/v235/miller24a.html}.

\bibitem{crystflow}
\bibinfo{author}{Luo, X.~S.} \emph{et~al.}
\newblock \bibinfo{title}{{CrystalFlow: a flow-based generative model for
  crystalline materials}}.
\newblock \emph{\bibinfo{journal}{Nat. Commun.}} \textbf{\bibinfo{volume}{16}},
  \bibinfo{pages}{9267} (\bibinfo{year}{2025}).
\newblock \urlprefix\url{https://doi.org/10.1038/s41467-025-64364-4}.

\bibitem{omatg}
\bibinfo{author}{Höllmer, P.} \emph{et~al.} \emph{\bibinfo{title}{{Open
  Materials Generation with Stochastic Interpolants}}}.
\newblock \emph{\bibinfo{booktitle}{Proc. 42nd Int. Conf. Mach. Learn.}}, Vol.
  \bibinfo{volume}{267} of \emph{\bibinfo{series}{Proceedings of Machine
  Learning Research}}, \bibinfo{pages}{23417--23450} (\bibinfo{year}{2025}).
\newblock \urlprefix\url{https://doi.org/10.48550/arXiv.2502.02582}.

\bibitem{crysbfn}
\bibinfo{author}{Wu, H.} \emph{et~al.} \emph{\bibinfo{title}{{A Periodic
  Bayesian Flow for Material Generation}}}.
\newblock \emph{\bibinfo{booktitle}{International Conference on Learning
  Representations}} (\bibinfo{year}{2025}).
\newblock \urlprefix\url{https://doi.org/10.48550/arXiv.2502.02016}.

\bibitem{diffcsppp}
\bibinfo{author}{Jiao, R.}, \bibinfo{author}{Huang, W.}, \bibinfo{author}{Liu,
  Y.}, \bibinfo{author}{Zhao, D.} \& \bibinfo{author}{Liu, Y.}
  \emph{\bibinfo{title}{{Space Group Constrained Crystal Generation}}}.
\newblock \emph{\bibinfo{booktitle}{International Conference on Learning
  Representations}} (\bibinfo{year}{2024}).
\newblock \urlprefix\url{https://doi.org/10.48550/arXiv.2402.03992}.

\bibitem{symmcd}
\bibinfo{author}{Levy, D.} \emph{et~al.} \emph{\bibinfo{title}{{SymmCD:
  Symmetry-Preserving Crystal Generation with Diffusion Models}}}.
\newblock \emph{\bibinfo{booktitle}{International Conference on Learning
  Representations}} (\bibinfo{year}{2025}).
\newblock \urlprefix\url{https://doi.org/10.48550/arXiv.2502.03638}.

\bibitem{adit}
\bibinfo{author}{Joshi, C.~K.} \emph{et~al.} \emph{\bibinfo{title}{{All-atom
  Diffusion Transformers: Unified generative modelling of molecules and
  materials}}}.
\newblock \emph{\bibinfo{booktitle}{Proc. 42nd Int. Conf. Mach. Learn.}}, Vol.
  \bibinfo{volume}{267} of \emph{\bibinfo{series}{Proceedings of Machine
  Learning Research}}, \bibinfo{pages}{28393--28417} (\bibinfo{year}{2025}).
\newblock \urlprefix\url{https://proceedings.mlr.press/v267/joshi25a.html}.

\bibitem{crystaldit}
\bibinfo{author}{Yi, X.} \emph{et~al.}
\newblock \bibinfo{title}{{CrystalDiT: Simple Diffusion Transformers for
  Crystal Generation}}.
\newblock \emph{\bibinfo{journal}{Proc. AAAI Conf. Artif. Intell.}}
  \textbf{\bibinfo{volume}{40}}, \bibinfo{pages}{1462--1470}
  (\bibinfo{year}{2026}).
\newblock \urlprefix\url{https://doi.org/10.1609/aaai.v40i2.37121}.

\bibitem{dao}
\bibinfo{author}{Wu, L.} \emph{et~al.}
\newblock \bibinfo{title}{{Siamese foundation models for crystal structure
  prediction}}.
\newblock \emph{\bibinfo{journal}{Nat. Commun.}} \textbf{\bibinfo{volume}{17}},
  \bibinfo{pages}{6103} (\bibinfo{year}{2026}).
\newblock \urlprefix\url{https://doi.org/10.1038/s41467-026-72362-3}.

\bibitem{crystallm}
\bibinfo{author}{Antunes, L.~M.}, \bibinfo{author}{Butler, K.~T.} \&
  \bibinfo{author}{Grau-Crespo, R.}
\newblock \bibinfo{title}{{Crystal structure generation with autoregressive
  large language modeling}}.
\newblock \emph{\bibinfo{journal}{Nat. Commun.}} \textbf{\bibinfo{volume}{15}},
  \bibinfo{pages}{10570} (\bibinfo{year}{2024}).
\newblock \urlprefix\url{https://doi.org/10.1038/s41467-024-54639-7}.

\bibitem{mat2}
\bibinfo{author}{Yan, K.~Q.} \emph{et~al.} \emph{\bibinfo{title}{{Invariant
  Tokenization of Crystalline Materials for Language Model Enabled
  Generation}}}.
\newblock \emph{\bibinfo{booktitle}{Adv. Neural Inf. Process. Syst.}},
  Vol.~\bibinfo{volume}{37}, \bibinfo{pages}{125050--125072}
  (\bibinfo{year}{2024}).
\newblock
  \urlprefix\url{https://proceedings.neurips.cc/paper\_files/paper/2024/hash/e23133d34964a0a09f6d076fc4b922a4-Abstract-Conference.html}.

\bibitem{crystalformer}
\bibinfo{author}{Cao, Z.}, \bibinfo{author}{Luo, X.}, \bibinfo{author}{Lv, J.}
  \& \bibinfo{author}{Wang, L.}
\newblock \bibinfo{title}{{Space group informed transformer for crystalline
  materials generation}}.
\newblock \emph{\bibinfo{journal}{Sci. Bull.}} \textbf{\bibinfo{volume}{70}},
  \bibinfo{pages}{3522--3533} (\bibinfo{year}{2025}).
\newblock \urlprefix\url{https://doi.org/10.1016/j.scib.2025.09.035}.

\bibitem{ar}
\bibinfo{author}{Meng, Z.} \emph{et~al.}
\newblock \bibinfo{title}{{CrystalAR: Autoregressive Modeling for Symmetric
  Crystal Generation}}.
\newblock \emph{\bibinfo{journal}{arXiv:2610.27762}}  (\bibinfo{year}{2026}).
\newblock \urlprefix\url{https://arxiv.org/abs/2610.27762}.

\bibitem{mattergpt}
\bibinfo{author}{Chen, Y.} \emph{et~al.}
\newblock \bibinfo{title}{{MatterGPT: A Generative Transformer for
  Multi-Property Inverse Design of Solid-State Materials}}.
\newblock \emph{\bibinfo{journal}{arXiv:2408.07608}}  (\bibinfo{year}{2024}).
\newblock \urlprefix\url{https://arxiv.org/abs/2408.07608}.

\bibitem{uni3dar}
\bibinfo{author}{Lu, S.} \emph{et~al.}
\newblock \bibinfo{title}{{Unified Cross-Scale 3D Generation and Understanding
  via Autoregressive Modeling}}.
\newblock \emph{\bibinfo{journal}{arXiv:2503.16278}}  (\bibinfo{year}{2025}).
\newblock \urlprefix\url{https://doi.org/10.48550/arXiv.2503.16278}.

\bibitem{flowllm}
\bibinfo{author}{Sriram, A.}, \bibinfo{author}{Miller, B.~K.},
  \bibinfo{author}{Chen, R. T.~Q.} \& \bibinfo{author}{Wood, B.~M.}
  \emph{\bibinfo{title}{{FlowLLM: Flow Matching for Material Generation with
  Large Language Models as Base Distributions}}}.
\newblock \emph{\bibinfo{booktitle}{Adv. Neural Inf. Process. Syst.}},
  Vol.~\bibinfo{volume}{37}, \bibinfo{pages}{46025--46046}
  (\bibinfo{year}{2024}).
\newblock \urlprefix\url{https://doi.org/10.52202/079017-1464}.

\bibitem{cg}
\bibinfo{author}{Zhang, Z.} \emph{et~al.}
\newblock \bibinfo{title}{{CGTransformer: A Topology-Aware Autoregressive
  Framework for Crystal Generation and Inverse Design}}.
\newblock \emph{\bibinfo{journal}{arXiv:2611.18303}}  (\bibinfo{year}{2026}).
\newblock \urlprefix\url{https://arxiv.org/abs/2611.18303}.

\bibitem{alam}
\bibinfo{author}{Alampara, N.}, \bibinfo{author}{Miret, S.} \&
  \bibinfo{author}{Jablonka, K.~M.}
\newblock \bibinfo{title}{{Less can be more for predicting properties with
  large language models}}.
\newblock \emph{\bibinfo{journal}{Nat. Comput. Sci.}}
  \textbf{\bibinfo{volume}{6}}, \bibinfo{pages}{1124--1132}
  (\bibinfo{year}{2026}).
\newblock \urlprefix\url{https://doi.org/10.1038/s43588-026-01045-2}.

\bibitem{transform}
\bibinfo{author}{Vaswani, A.} \emph{et~al.} \emph{\bibinfo{title}{{Attention Is
  All You Need}}}.
\newblock \emph{\bibinfo{booktitle}{Adv. Neural Inf. Process. Syst.}},
  Vol.~\bibinfo{volume}{30} (\bibinfo{year}{2017}).
\newblock
  \urlprefix\url{https://papers.nips.cc/paper/7181-attention-is-all-you-need}.

\bibitem{ms}
\bibinfo{author}{Yang, H.} \emph{et~al.}
\newblock \bibinfo{title}{{MatterSim: A Deep Learning Atomistic Model Across
  Elements, Temperatures and Pressures}}.
\newblock \emph{\bibinfo{journal}{arXiv:2405.04967}}  (\bibinfo{year}{2024}).
\newblock \urlprefix\url{https://arxiv.org/abs/2405.04967}.

\bibitem{hotpp}
\bibinfo{author}{Wang, J.} \emph{et~al.}
\newblock \bibinfo{title}{{E(n)-Equivariant cartesian tensor message passing
  interatomic potential}}.
\newblock \emph{\bibinfo{journal}{Nat. Commun.}} \textbf{\bibinfo{volume}{15}},
  \bibinfo{pages}{7607} (\bibinfo{year}{2024}).
\newblock \urlprefix\url{https://doi.org/10.1038/s41467-024-51886-6}.

\bibitem{hotrelax}
\bibinfo{author}{Yu, S.} \emph{et~al.}
\newblock \bibinfo{title}{{High-order tensor neural network for iteration-free
  structure relaxation}}.
\newblock \emph{\bibinfo{journal}{Nat. Commun.}} \textbf{\bibinfo{volume}{17}},
  \bibinfo{pages}{12388} (\bibinfo{year}{2026}).
\newblock \urlprefix\url{https://doi.org/10.1038/s41467-026-79929-0}.

\bibitem{wbg}
\bibinfo{author}{Brunin, G.}, \bibinfo{author}{Ricci, F.}, \bibinfo{author}{Ha,
  V.-A.}, \bibinfo{author}{Rignanese, G.-M.} \& \bibinfo{author}{Hautier, G.}
\newblock \bibinfo{title}{{Transparent conducting materials discovery using
  high-throughput computing}}.
\newblock \emph{\bibinfo{journal}{npj Comput. Mater.}}
  \textbf{\bibinfo{volume}{5}}, \bibinfo{pages}{63} (\bibinfo{year}{2019}).
\newblock \urlprefix\url{https://doi.org/10.1038/s41524-019-0200-5}.

\bibitem{mpcorr}
\bibinfo{author}{Wang, A.} \emph{et~al.}
\newblock \bibinfo{title}{{A framework for quantifying uncertainty in DFT
  energy corrections}}.
\newblock \emph{\bibinfo{journal}{Sci. Rep.}} \textbf{\bibinfo{volume}{11}},
  \bibinfo{pages}{15496} (\bibinfo{year}{2021}).
\newblock \urlprefix\url{https://doi.org/10.1038/s41598-021-94550-5}.

\bibitem{mp}
\bibinfo{author}{Jain, A.} \emph{et~al.}
\newblock \bibinfo{title}{{Commentary: The Materials Project: A materials
  genome approach to accelerating materials innovation}}.
\newblock \emph{\bibinfo{journal}{APL Mater.}} \textbf{\bibinfo{volume}{1}},
  \bibinfo{pages}{011002} (\bibinfo{year}{2013}).
\newblock \urlprefix\url{https://doi.org/10.1063/1.4812323}.

\bibitem{mpapi}
\bibinfo{author}{Ong, S.~P.} \emph{et~al.}
\newblock \bibinfo{title}{{The Materials Application Programming Interface
  (API): A simple, flexible and efficient API for materials data based on
  REpresentational State Transfer (REST) principles}}.
\newblock \emph{\bibinfo{journal}{Comput. Mater. Sci.}}
  \textbf{\bibinfo{volume}{97}}, \bibinfo{pages}{209--215}
  (\bibinfo{year}{2015}).
\newblock \urlprefix\url{https://doi.org/10.1016/j.commatsci.2014.10.037}.

\bibitem{lemat}
\bibinfo{author}{Betala, S.} \emph{et~al.}
\newblock \bibinfo{title}{{LeMat-GenBench: a unified evaluation framework for
  crystal generative models}}.
\newblock \emph{\bibinfo{journal}{npj Comput. Mater.}}  (\bibinfo{year}{2026}).
\newblock \urlprefix\url{https://doi.org/10.1038/s41524-026-02342-0}.

\bibitem{pbe}
\bibinfo{author}{Perdew, J.~P.}, \bibinfo{author}{Burke, K.} \&
  \bibinfo{author}{Ernzerhof, M.}
\newblock \bibinfo{title}{{Generalized Gradient Approximation Made Simple}}.
\newblock \emph{\bibinfo{journal}{Phys. Rev. Lett.}}
  \textbf{\bibinfo{volume}{77}}, \bibinfo{pages}{3865--3868}
  (\bibinfo{year}{1996}).
\newblock \urlprefix\url{https://doi.org/10.1103/PhysRevLett.77.3865}.

\bibitem{dudarev1998}
\bibinfo{author}{Dudarev, S.~L.}, \bibinfo{author}{Botton, G.~A.},
  \bibinfo{author}{Savrasov, S.~Y.}, \bibinfo{author}{Humphreys, C.~J.} \&
  \bibinfo{author}{Sutton, A.~P.}
\newblock \bibinfo{title}{{Electron-energy-loss spectra and the structural
  stability of nickel oxide: An LSDA+U study}}.
\newblock \emph{\bibinfo{journal}{Phys. Rev. B}} \textbf{\bibinfo{volume}{57}},
  \bibinfo{pages}{1505--1509} (\bibinfo{year}{1998}).
\newblock \urlprefix\url{https://doi.org/10.1103/PhysRevB.57.1505}.

\bibitem{jain2011}
\bibinfo{author}{Jain, A.} \emph{et~al.}
\newblock \bibinfo{title}{{Formation enthalpies by mixing GGA and GGA+U
  calculations}}.
\newblock \emph{\bibinfo{journal}{Phys. Rev. B}} \textbf{\bibinfo{volume}{84}},
  \bibinfo{pages}{045115} (\bibinfo{year}{2011}).
\newblock \urlprefix\url{https://doi.org/10.1103/PhysRevB.84.045115}.

\bibitem{borlido2019}
\bibinfo{author}{Borlido, P.} \emph{et~al.}
\newblock \bibinfo{title}{{Large-Scale Benchmark of Exchange--Correlation
  Functionals for the Determination of Electronic Band Gaps of Solids}}.
\newblock \emph{\bibinfo{journal}{J. Chem. Theory Comput.}}
  \textbf{\bibinfo{volume}{15}}, \bibinfo{pages}{5069--5079}
  (\bibinfo{year}{2019}).
\newblock \urlprefix\url{https://doi.org/10.1021/acs.jctc.9b00322}.

\bibitem{grossmann2026}
\bibinfo{author}{Großmann, M.}, \bibinfo{author}{Thieme, M.},
  \bibinfo{author}{Grunert, M.} \& \bibinfo{author}{Runge, E.}
\newblock \bibinfo{title}{{Many-body perturbation theory vs. density functional
  theory: a systematic benchmark for band gaps of solids}}.
\newblock \emph{\bibinfo{journal}{npj Comput. Mater.}}
  \textbf{\bibinfo{volume}{12}}, \bibinfo{pages}{25} (\bibinfo{year}{2026}).
\newblock \urlprefix\url{https://doi.org/10.1038/s41524-025-01855-4}.

\bibitem{hse03}
\bibinfo{author}{Heyd, J.}, \bibinfo{author}{Scuseria, G.~E.} \&
  \bibinfo{author}{Ernzerhof, M.}
\newblock \bibinfo{title}{{Hybrid functionals based on a screened Coulomb
  potential}}.
\newblock \emph{\bibinfo{journal}{J. Chem. Phys.}}
  \textbf{\bibinfo{volume}{118}}, \bibinfo{pages}{8207--8215}
  (\bibinfo{year}{2003}).
\newblock \urlprefix\url{https://doi.org/10.1063/1.1564060}.

\bibitem{hse06}
\bibinfo{author}{Krukau, A.~V.}, \bibinfo{author}{Vydrov, O.~A.},
  \bibinfo{author}{Izmaylov, A.~F.} \& \bibinfo{author}{Scuseria, G.~E.}
\newblock \bibinfo{title}{{Influence of the exchange screening parameter on the
  performance of screened hybrid functionals}}.
\newblock \emph{\bibinfo{journal}{J. Chem. Phys.}}
  \textbf{\bibinfo{volume}{125}}, \bibinfo{pages}{224106}
  (\bibinfo{year}{2006}).
\newblock \urlprefix\url{https://doi.org/10.1063/1.2404663}.

\bibitem{hotham}
\bibinfo{author}{Liang, Z.} \emph{et~al.}
\newblock \bibinfo{title}{{Hot-Ham: an accurate and efficient E(3)-equivariant
  machine-learning electronic structures calculation framework}}.
\newblock \emph{\bibinfo{journal}{Chin. Phys. Lett.}}
  \textbf{\bibinfo{volume}{43}}, \bibinfo{pages}{020704}
  (\bibinfo{year}{2026}).
\newblock \urlprefix\url{https://doi.org/10.1088/0256-307X/43/2/020704}.

\bibitem{alex}
\bibinfo{author}{Schmidt, J.} \emph{et~al.}
\newblock \bibinfo{title}{{Large-scale machine-learning-assisted exploration of
  the whole materials space}}.
\newblock \bibinfo{howpublished}{Materials Cloud Archive 2022.126}
  (\bibinfo{year}{2022}).
\newblock \urlprefix\url{https://doi.org/10.24435/materialscloud:m7-50}.

\bibitem{alex2024}
\bibinfo{author}{Schmidt, J.} \emph{et~al.}
\newblock \bibinfo{title}{{Improving machine-learning models in materials
  science through large datasets}}.
\newblock \emph{\bibinfo{journal}{Mater. Today Phys.}}
  \textbf{\bibinfo{volume}{48}}, \bibinfo{pages}{101560}
  (\bibinfo{year}{2024}).
\newblock \urlprefix\url{https://doi.org/10.1016/j.mtphys.2024.101560}.

\bibitem{film}
\bibinfo{author}{Perez, E.}, \bibinfo{author}{Strub, F.},
  \bibinfo{author}{De~Vries, H.}, \bibinfo{author}{Dumoulin, V.} \&
  \bibinfo{author}{Courville, A.}
\newblock \bibinfo{title}{{FiLM: Visual Reasoning with a General Conditioning
  Layer}}.
\newblock \emph{\bibinfo{journal}{Proc. AAAI Conf. Artif. Intell.}}
  \textbf{\bibinfo{volume}{32}} (\bibinfo{year}{2018}).
\newblock \urlprefix\url{https://doi.org/10.1609/aaai.v32i1.11671}.

\bibitem{dit}
\bibinfo{author}{Peebles, W.} \& \bibinfo{author}{Xie, S.}
  \emph{\bibinfo{title}{{Scalable Diffusion Models with Transformers}}}.
\newblock \emph{\bibinfo{booktitle}{Proc. IEEE/CVF Int. Conf. Comput. Vis.}},
  \bibinfo{pages}{4172--4182} (\bibinfo{year}{2023}).
\newblock \urlprefix\url{https://doi.org/10.1109/ICCV51070.2023.00387}.

\bibitem{next}
\bibinfo{author}{Mu, J.}, \bibinfo{author}{He, L.}, \bibinfo{author}{Zhu, X.}
  \& \bibinfo{author}{Yin, S.}
\newblock \bibinfo{title}{{NextCrystal: A Symmetry-Driven Generative Framework
  for Crystal Structure Prediction}}.
\newblock \emph{\bibinfo{journal}{Chin. Phys. Lett.}}
  \textbf{\bibinfo{volume}{43}}, \bibinfo{pages}{100802}
  (\bibinfo{year}{2026}).
\newblock \urlprefix\url{https://doi.org/10.1088/0256-307X/43/10/100802}.

\bibitem{adam}
\bibinfo{author}{Loshchilov, I.} \& \bibinfo{author}{Hutter, F.}
  \emph{\bibinfo{title}{{Decoupled Weight Decay Regularization}}}.
\newblock \emph{\bibinfo{booktitle}{International Conference on Learning
  Representations}} (\bibinfo{year}{2019}).
\newblock \urlprefix\url{https://openreview.net/forum?id=Bkg6RiCqY7}.

\bibitem{cos}
\bibinfo{author}{Loshchilov, I.} \& \bibinfo{author}{Hutter, F.}
  \emph{\bibinfo{title}{{SGDR: Stochastic Gradient Descent with Warm
  Restarts}}}.
\newblock \emph{\bibinfo{booktitle}{International Conference on Learning
  Representations}} (\bibinfo{year}{2017}).
\newblock \urlprefix\url{https://openreview.net/forum?id=Skq89Scxx}.

\bibitem{pymat}
\bibinfo{author}{Ong, S.~P.} \emph{et~al.}
\newblock \bibinfo{title}{{Python Materials Genomics (pymatgen): A robust,
  open-source python library for materials analysis}}.
\newblock \emph{\bibinfo{journal}{Comput. Mater. Sci.}}
  \textbf{\bibinfo{volume}{68}}, \bibinfo{pages}{314--319}
  (\bibinfo{year}{2013}).
\newblock \urlprefix\url{https://doi.org/10.1016/j.commatsci.2012.10.028}.

\bibitem{fire}
\bibinfo{author}{Bitzek, E.}, \bibinfo{author}{Koskinen, P.},
  \bibinfo{author}{Gähler, F.}, \bibinfo{author}{Moseler, M.} \&
  \bibinfo{author}{Gumbsch, P.}
\newblock \bibinfo{title}{{Structural Relaxation Made Simple}}.
\newblock \emph{\bibinfo{journal}{Phys. Rev. Lett.}}
  \textbf{\bibinfo{volume}{97}}, \bibinfo{pages}{170201}
  (\bibinfo{year}{2006}).
\newblock \urlprefix\url{https://doi.org/10.1103/PhysRevLett.97.170201}.

\bibitem{ase}
\bibinfo{author}{Larsen, A.~H.} \emph{et~al.}
\newblock \bibinfo{title}{{The atomic simulation environment---a Python library
  for working with atoms}}.
\newblock \emph{\bibinfo{journal}{J. Phys.: Condens. Matter}}
  \textbf{\bibinfo{volume}{29}}, \bibinfo{pages}{273002}
  (\bibinfo{year}{2017}).
\newblock \urlprefix\url{https://doi.org/10.1088/1361-648X/aa680e}.

\bibitem{vasp}
\bibinfo{author}{Kresse, G.} \& \bibinfo{author}{Furthmüller, J.}
\newblock \bibinfo{title}{{Efficient iterative schemes for ab initio
  total-energy calculations using a plane-wave basis set}}.
\newblock \emph{\bibinfo{journal}{Phys. Rev. B}} \textbf{\bibinfo{volume}{54}},
  \bibinfo{pages}{11169--11186} (\bibinfo{year}{1996}).
\newblock \urlprefix\url{https://doi.org/10.1103/PhysRevB.54.11169}.

\bibitem{at2}
\bibinfo{author}{Ganose, A.~M.} \emph{et~al.}
\newblock \bibinfo{title}{{Atomate2: modular workflows for materials science}}.
\newblock \emph{\bibinfo{journal}{Digit. Discov.}}
  \textbf{\bibinfo{volume}{4}}, \bibinfo{pages}{1944--1973}
  (\bibinfo{year}{2025}).
\newblock \urlprefix\url{https://doi.org/10.1039/D5DD00019J}.

\bibitem{paw}
\bibinfo{author}{Blöchl, P.~E.}
\newblock \bibinfo{title}{{Projector augmented-wave method}}.
\newblock \emph{\bibinfo{journal}{Phys. Rev. B}} \textbf{\bibinfo{volume}{50}},
  \bibinfo{pages}{17953--17979} (\bibinfo{year}{1994}).
\newblock \urlprefix\url{https://doi.org/10.1103/PhysRevB.50.17953}.

\bibitem{vasppaw}
\bibinfo{author}{Kresse, G.} \& \bibinfo{author}{Joubert, D.}
\newblock \bibinfo{title}{{From ultrasoft pseudopotentials to the projector
  augmented-wave method}}.
\newblock \emph{\bibinfo{journal}{Phys. Rev. B}} \textbf{\bibinfo{volume}{59}},
  \bibinfo{pages}{1758--1775} (\bibinfo{year}{1999}).
\newblock \urlprefix\url{https://doi.org/10.1103/PhysRevB.59.1758}.

\bibitem{spg}
\bibinfo{author}{Togo, A.}, \bibinfo{author}{Shinohara, K.} \&
  \bibinfo{author}{Tanaka, I.}
\newblock \bibinfo{title}{{Spglib: a software library for crystal symmetry
  search}}.
\newblock \emph{\bibinfo{journal}{Sci. Technol. Adv. Mater. Methods}}
  \textbf{\bibinfo{volume}{4}}, \bibinfo{pages}{2384822}
  (\bibinfo{year}{2024}).
\newblock \urlprefix\url{https://doi.org/10.1080/27660400.2024.2384822}.

\end{thebibliography}

\section*{Acknowledgements}
Calculations used supercomputers at the High-Performance Computing Center of the Collaborative Innovation Center of Advanced Microstructures and the High-Performance Supercomputing Center of Nanjing University.

\noindent\textbf{Funding}\par
This work was supported by the National Natural Science Foundation of China (Grant Nos. 12125404, T2495231, and 12504277), the National Key R\&D Program of China (Grant No. 2022YFA1403201), the Advanced Materials-National Science and Technology Major Project (Grant No. 2024ZD0607000), the Basic Research Program of Jiangsu (Grant Nos. BK20233001, BK20241253, and BK20253009), the Fundamental and Interdisciplinary Disciplines Breakthrough Plan of the Ministry of Education of China (Grant No. JYB2025XDXM413), the Science Challenge Project (Grant No. TZ2025013), the AI \& AI for Science program of Nanjing University, the Artificial Intelligence and Quantum Physics (AIQ) program of Nanjing University, and the Fundamental Research Funds for the Central Universities.

\section*{Author Contributions}
J. Wan developed the model architecture and performed model training. Z.Z. wrote the manuscript and performed the DFT calculations. H.Z. carried out code review and benchmark design. J. Wang and J.S. conceived and designed the research, analyzed the results, revised the manuscript, and supervised the work.

\section*{Competing Interests}
The authors declare that they have no competing interests.

\clearpage
\section*{Figures and Tables}

\clearpage

\clearpage

\clearpage

\clearpage

\begin{table}[p]
\caption{Composition-conditioned crystal structure prediction on MP-20.}\label{tab:mp20}
\centering\footnotesize
\setlength{\tabcolsep}{4.0pt}
\begin{tabularx}{\linewidth}{@{}>{\raggedright\arraybackslash}Xccccc@{}}
\toprule
Model & Params & MR@1 (\%) $\uparrow$ & RMSE@1 $\downarrow$ & MR@20 (\%) $\uparrow$ & RMSE@20 $\downarrow$ \\
\midrule
\multicolumn{6}{@{}l}{\textit{Diffusion, flow, and stochastic interpolant models}} \\
CDVAE\cite{cdvae,diff} & --- & 33.90 & 0.1045 & 66.95 & 0.1026 \\
DiffCSP\cite{diff} & --- & 51.49 & 0.0631 & 77.93 & 0.0492 \\
EquiCSP\cite{equicsp} & --- & 57.59 & 0.0510 & --- & --- \\
FlowMM\cite{flow} & --- & 61.39 & 0.0566 & --- & --- \\
CrystalFlow\cite{crystflow} & --- & 62.02 & 0.0710 & 78.34 & 0.0577 \\
CrysBFN\cite{crysbfn} & --- & \textbf{64.35} & 0.0433 & --- & --- \\
OMatG\cite{omatg}$^\ddagger$ & --- & \underline{63.75} & 0.0720 & --- & --- \\
\multicolumn{6}{@{}l}{\textit{Autoregressive and staged models}} \\
CrystaLLM\cite{crystallm} & 200 M & 58.70 & \underline{0.0408} & 73.97 & \textbf{0.0349} \\
Mat2Seq\cite{mat2} & 200 M & 61.30 & \textbf{0.040} & 75.30 & \underline{0.037} \\
CGTransformer (ESG)\cite{cg} & 200 M & 63.24 & 0.0438 & 76.43 & 0.0494 \\
\rowcolor{stageblue} StageCrystal & 65.42 M & 61.32/61.01 & 0.0510/0.0526 & 80.73 & 0.0816 \\
\rowcolor{stageblue} StageCrystal (multi-scale) & 65.42 M & 61.32/61.01 & 0.0510/0.0526 & 81.30$\pm$0.16 & 0.0802$\pm$0.0006 \\
\rowcolor{stageblue} StageCrystal-Flow & 68.10 M & 62.26 & 0.0472 & \underline{82.18$\pm$0.12} & 0.0669$\pm$0.0004 \\
\rowcolor{stageblue} StageCrystal-Hybrid$^*$ & 94.78 M & --- & --- & \textbf{83.64} & 0.0715 \\
\multicolumn{6}{@{}l}{\textit{Space-group and site prediction (composition only)}} \\
NextCrystal\cite{next} & --- & --- & --- & 81.70 & --- \\
\midrule
\multicolumn{6}{@{}l}{\textit{Ground-truth space group additionally provided}} \\
CrystalAR\cite{ar} & 33 M & 62.92 & 0.0585 & 74.55 & 0.0655 \\
\bottomrule
\end{tabularx}
\tabnote{MR@1 and MR@20 denote single-candidate and 20-candidate match rates; RMSE is the mean dimensionless normalized RMS displacement over matched targets. Among composition-only validity-filtered models, best and second-best values per column are \textbf{bolded} and \underline{underlined}; light-blue shading highlights StageCrystal variants, whose parameter counts sum lattice and coordinate modules. Slashed StageCrystal MR@1 values list deterministic greedy decoding and low-perturbation sampling; entries with $\pm$ report mean $\pm$ s.d.\ across $n=5$ independent runs (Supplementary Table~10). $^*$StageCrystal-Hybrid combines flow-matching and L1-FiLM lattice proposals within the identical 20-candidate budget sharing the coordinate decoder (single run; Supplementary Table~11). $^\ddagger$Filtered OMatG result (unfiltered single-candidate: 69.83\%/0.0741). Citations indicate source methods and benchmark figures; ``---'' denotes unreported values.}
\end{table}

\begin{table}[p]
\caption{Ablation of composition-conditioned lattice modulation (FiLM) on MP-20 CSP.}\label{tab:film}
\centering\footnotesize
\setlength{\tabcolsep}{2.2pt}
\begin{tabular*}{\linewidth}{@{}l@{\extracolsep{\fill}}cccc@{}}
\toprule
Model & MR@1 (\%) $\uparrow$ & RMSE@1 $\downarrow$ & MR@20 (\%) $\uparrow$ & RMSE@20 $\downarrow$ \\
\midrule
StageCrystal ($\sigma=0.55$) & 61.32/61.01 & 0.0510/0.0526 & 80.73 & 0.0816 \\
StageCrystal (w/o FiLM, $\sigma=0.55$) & 59.46/59.15 & 0.0514/0.0536 & 72.54 & 0.0653 \\
StageCrystal (w/o FiLM, $\sigma=1.30$) & --- & --- & 76.40 & 0.0751 \\
\bottomrule
\end{tabular*}
\tabnote{Both lattice modules were trained independently for 200 epochs with identical data and optimization settings and paired with the same coordinate decoder. Slashed single-candidate entries list greedy ($k=1,\sigma=0$) and low-perturbation ($T=0.8,k=5,\sigma=0.05$) results; 20-candidate rows report matched perturbation ($\sigma=0.55$) and validation-tuned perturbation ($\sigma=1.30$; Supplementary Table~3) for the w/o FiLM variant. RMSE is averaged over matched targets; ``---'' denotes not applicable.}
\end{table}

\begin{table}[p]
\caption{Structure screening and target band-gap hits at 3.0~eV across three StageCrystal configurations.}
\label{tab:bandgap}
\centering\footnotesize
\setlength{\tabcolsep}{2.2pt}
\renewcommand{\tabularxcolumn}[1]{m{#1}}
\begin{tabularx}{\linewidth}{@{}>{\raggedright\arraybackslash}Xrrrrrrr@{}}
\toprule
Configuration & \shortstack{S\\(\%)} & \shortstack{U\\(\%)} & \shortstack{N\\(\%)} & \shortstack{SUN\\(\%)} & \shortstack{Target\\hits} & \shortstack{In-SUN\\hit (\%)} & \shortstack{Target\\yield (\%)} \\
\midrule
StageCrystal & 67.1 & 75.1 & 48.8 & 17.6 & 63 & 35.80 & 6.3 \\
StageCrystal\newline (w/o FiLM) & 68.0 & 74.6 & 46.0 & 16.1 & 43 & 26.71 & 4.3 \\
StageCrystal\newline (w/o cross-attention) & 72.6 & 67.6 & 37.8 & 11.7 & 32 & 27.35 & 3.2 \\
\bottomrule
\end{tabularx}
\tabnote{S, U, and N denote stable, unique, and novel; SUN denotes their intersection. Each configuration samples 1,000 initial structures targeting the $[2.75,3.25]$~eV window. In-SUN hit rate divides target hits by total SUN structures; target yield divides target hits by 1,000. The w/o FiLM variant still reads element tokens in the lattice encoder, whereas w/o cross-attention supplies composition, predicted lattice, and target band gap as a coordinate sequence prefix.}
\end{table}

\clearpage
\begin{center}
  {\fontsize{16}{20}\selectfont\bfseries Supplementary Information\par}
  \vspace{6pt}
  {\fontsize{12}{16}\selectfont Staged Crystal Generation for Structure Prediction and Bandgap-Guided Discovery\par}
  \vspace{6pt}
  {\small Jiaqi Wan\textsuperscript{\textdagger}, Zhennan Zhang\textsuperscript{\textdagger}, Haoting Zhang, Junjie Wang\textsuperscript{*}, and Jian Sun\textsuperscript{*}\par}
  \vspace{4pt}
  {\footnotesize National Laboratory of Solid State Microstructures, School of Physics and Collaborative Innovation Center of Advanced Microstructures, Nanjing University, Nanjing 210093, China\par}
\end{center}
\vspace{6pt}

\SIpart{si-notes}{Supplementary Notes}

\SInote{Supplementary Note 1}{Datasets, splits, and crystal representation}

\SIsub{1.1}{MP-20 and Alex-MP-20 sources and splits}

Composition-conditioned CSP adopts the MP-20 60--20--20 split shared by CDVAE, DiffCSP, and CrystaLLM\cite{cdvae,diff,crystallm}, yielding 27,136 training, 9,047 validation, and 9,046 test crystals with up to 20 atoms per unit cell. Band-gap-guided inverse design uses the Alex-MP-20 dataset and original split released with MatterGen\cite{mattergen,alex,alex2024,mp}, reading band-gap labels from property-annotated structures.

\SIsub{1.2}{Cell canonicalization, atom ordering, and periodic translation augmentation}

On MP-20, every unit cell undergoes Niggli reduction without primitive-cell atom-count reduction, strictly preserving the original atom count across all 45,229 crystals. Atomic sequences follow CGTransformer's ESG ordering\cite{cg}: atoms are sorted in non-decreasing order of atomic number, grouped by Wyckoff letter, ordered within each group by breadth-first traversal depth on the periodic quotient graph, and tie-broken by barycentric graph-embedding coordinates. The same permutation reorders both atomic species and fractional coordinates. At test inference, only the atomic-number-sorted chemical formula is provided.

During coordinate training, a random 3D translation vector $\boldsymbol{t}$ is sampled independently per crystal with each component drawn uniformly from $[-0.15,0.15)$, updating all fractional coordinates as $\boldsymbol{x}_i'=(\boldsymbol{x}_i+\boldsymbol{t})\bmod 1$. This shifts the unit-cell origin while leaving lattice parameters and periodic relative positions invariant. Translation augmentation runs with 50\% probability during MP-20 training (retaining canonical origin-anchored geometries for the other 50\%) and on all samples during band-gap training, keeping atom ordering fixed.

\SIsub{1.3}{Element and coordinate token boundaries and variable-length batching}

Element sequences list atomic numbers for all unit-cell atoms (with repetitions allowed), bounded by BOS and EOS tokens and right-padded with PAD tokens within each minibatch. After quantizing fractional coordinates into $3n$ bins (Methods), coordinate decoding starts from BOS and generates $3n$ tokens sequentially, with valid length determined by the composition. Both attention and cross-entropy loss mask out PAD positions so that loss averages exclusively over valid next-token predictions.

\SIsub{1.4}{Property labels, band-gap distribution, and the 3.0 eV target}

Alex-MP-20 contains 38,950 training and 4,345 validation crystals with band-gap labels (43,295 total). All three band-gap-design modules train solely on the 38,950 labeled training crystals, among which 24,066 (61.79\%) have zero band gap and only 1,157 (2.97\%) fall inside $[2.75,3.25]$~eV. Setting the generation target to 3.0~eV tests the model's ability to propose candidates in this long-tail sparse regime. Band-gap count distributions appear in Supplementary Fig.~2, and hit counts across acceptance windows appear in Supplementary Table~7.

\SInote{Supplementary Note 2}{Module architecture, training, and conditioned generation}

\SIsub{2.1}{Chemical composition generator and property conditioning}

The composition module projects the scalar target band gap linearly into a condition prefix token added to positional and type embeddings. Starting from BOS, a causal Transformer\cite{transform} attends to the condition prefix and previously generated elements to predict the next element or EOS over the species vocabulary. At inference, logits are temperature-scaled and sampled with top-$k$ truncation until EOS or the length cap is reached. CSP bypasses this module and reads the given unit-cell composition directly.

\SIsub{2.2}{Lattice encoder, composition FiLM, stochastic perturbation, and SPD(3) flow-matching head}

The lattice encoder concatenates a learnable global token, an optional property token, and element embeddings, encoding composition through bidirectional self-attention. Each self-attention and feed-forward sublayer pairs with an independent two-layer MLP (hidden width 512) that reads the ordered atomic-number sequence to produce token-shared FiLM scale and shift coefficients\cite{film}. For the baseline regression variant (10 layers, 26.68~M in both CSP and band-gap tasks), a two-layer regression head maps the final-layer global token to all six lattice parameters jointly; during inference sampling, dropout is disabled and zero-mean Gaussian perturbations of scale $\sigma$ are injected into element embeddings and enabled FiLM coefficients (Supplementary Table~2).

For the $\mathrm{SPD}(3)$ flow-matching lattice module of StageCrystal-Flow (29.36~M; Supplementary Table~1), a 9-layer bidirectional FiLM encoder backbone is retained and concatenated global, masked-mean, and masked-max pooled features are projected into a 384-dimensional composition context $c$, feeding four AdaLN-Zero velocity MLP blocks $v_\theta(y_t,t,c)$ (width 384, hidden expansion $2\times$, zero-initialized output linear layer)\cite{dit}. Six lattice parameters $L=(a,b,c,\alpha,\beta,\gamma)$ map to the symmetric positive-definite metric tensor $G\in\mathrm{SPD}(3)$ and its log-Euclidean Voigt vector $v\in\mathbb{R}^6$ (Methods), standardized component-wise as $y_1=(v-\mu)/s$ using all 27,136 MP-20 training lattices. Eigenvalues of $\log G$ across the training set lie in $[0.724,7.590]$ and are safely clipped to $[-3,10]$ prior to matrix exponentiation at inverse mapping, yielding a maximum round-trip absolute error of $3.81\times10^{-6}$. At inference, each target runs the encoder once and integrates the probability-flow ODE from isotropic Gaussian priors $y_0=\tau\epsilon$ ($\epsilon\sim\mathcal{N}(0,I)$) without guidance amplification ($\mathrm{CFG}=1.0$) over 32 steps (31 second-order Heun steps plus one Euler step; 63 velocity evaluations), recovering strictly positive-definite $L_{\mathrm{pred}}$ via inverse standardization and $\exp(\log G)$; single-candidate deterministic inference uses $y_0=0$.

\SIsub{2.3}{Coordinate decoder, cross-attention, and prefix conditioning}

In the full coordinate module, element embeddings, lattice projections, and optional property projections concatenate into a conditioning key-value sequence. Each layer performs causal self-attention over coordinate prefixes, cross-attention over the conditioning sequence, and a feed-forward block, ending in a linear head over 100 coordinate bins (Fig.~2c). The prefix ablation removes cross-attention and prepends these condition tokens before the coordinate sequence for unified causal self-attention.

\SIsub{2.4}{Losses, optimization, training schedules, checkpoint selection, and SWA}

Composition and coordinate modules minimize next-token cross-entropy under teacher forcing. To mitigate quantization boundary artifacts, the MP-20 coordinate module applies periodic adjacent-bin label smoothing (0.96 on the ground-truth bin and 0.02 on each modulo-100 neighbor). The coordinate module reads reference lattices during training and predicted lattices during generation. The baseline L1 lattice head normalizes lengths by 10~\AA{} and angles by $180^\circ$ and minimizes mean L1 error; the flow-matching head minimizes straight-line conditional velocity MSE in standardized log-Euclidean space with $t\sim\mathrm{LogitNormal}(0,1)$ and $y_t=(1-t)y_0+ty_1$ ($R=8$ independent $(t,y_0)$ draws per encoder pass and 10\% unconditional composition dropout).

Each module trains with an independent AdamW optimizer\cite{adam} and cosine annealing schedule\cite{cos} (batch size 64, random seed 2025; Supplementary Table~12). On MP-20 baseline CSP, lattice and coordinate modules train for 200 epochs with dropout 0.1 and initial learning rate $3\times10^{-4}$ (5\% linear warmup, cosine decay to $10^{-6}$, weight decay 0.02 on non-embedding 2D weights, gradient clipping 1.0), selecting validation-optimal checkpoints (lattice: lowest validation normalized L1, epoch 189 at 0.0368 for full FiLM and epoch 191 at 0.0379 for w/o FiLM; coordinates: highest validation MR@20 over 2,000 stratified validation crystals, epoch 170). The flow-matching lattice module trains from scratch on MP-20 for 70 epochs (initial LR $3\times10^{-4}$, 5\% warmup, weight decay 0.05, dropout 0.15, post-warmup step EMA decay 0.997), selecting epoch 30 EMA via a cell-shape coverage proxy ($\mathrm{TightHit}_{\mathrm{all}}+0.5\,\mathrm{TightHit}_{11\text{--}20}$) on the 2,000 validation crystals. In StageCrystal-Flow, coordinate weights are not retrained; instead, three saved checkpoints from the original trajectory (epochs 100, 140, and 170) are equally averaged in FP64 ($\theta_{\mathrm{SWA}}=(\theta_{100}+\theta_{140}+\theta_{170})/3$) into one inference checkpoint. For band-gap design, composition, lattice, and coordinate modules train for 500, 200, and 300 epochs (initial LR $10^{-3}$, no warmup, cosine decay to $10^{-7}$), using final-epoch checkpoints.

\SIsub{2.5}{CSP sampling settings and leakage-free validation sweeps}

Single-candidate and 20-candidate MP-20 evaluations reuse identical checkpoints with dropout disabled, varying only fixed sampling parameters (Supplementary Table~2). To prevent test-set leakage, 20-candidate sampling hyperparameters were scanned and locked on 2,000 MP-20 validation crystals stratified by atom count: sweeping $\sigma\in[0.15,0.90]$ and nearby $(T,k)$ selected $(1.5,10,0.55)$ for baseline StageCrystal, while sweeping $\sigma\in[0.35,2.00]$ independently selected $\sigma=1.30$ for w/o FiLM (Supplementary Table~3 and Table~2).

Exploiting the explicit continuous perturbation knob $\sigma$, we stratified a seven-point validation sweep ($\sigma\in\{0.20,0.35,0.45,0.55,0.65,0.80,1.00\}$ at $T=1.5,k=10$ plus a low-perturbation anchor at $T=0.8,k=5,\sigma=0.05$) by atom count across the same 2,000 validation crystals. Compact cells peak at broad perturbations (1--5 atoms: 96.99\% at $\sigma=0.65$; 6--10: 86.69\% at $\sigma=0.80$), whereas larger cells peak at tighter scales (11--15: 75.28\% at $\sigma=0.45$; 16--20: 62.61\% at $\sigma=0.55$) and drop 5--13 percentage points at $\sigma=0.80\text{--}1.00$. Across 200 sub-draw validation trials within the exact 20-candidate budget, a size-agnostic ladder ($1\times\text{anchor}+4\times 0.35+8\times 0.55+5\times 0.80+2\times 1.00$) lifts validation MR@20 from 80.85\% (RMSE 0.0777) to $81.59\%\pm0.34\%$ (RMSE 0.0772), and a size-adaptive ladder ($n\le 10$: $1\times\text{anchor}+3\times 0.35+6\times 0.55+6\times 0.80+4\times 1.00$; $n>10$: $2\times\text{anchor}+6\times 0.35+8\times 0.55+4\times 0.80$) reaches $81.81\%\pm0.34\%$ (+0.96 percentage points; RMSE 0.0768). On matched RTX 5060 Ti hardware across all 9,046 MP-20 test targets (Supplementary Table~3), uniform $\sigma=0.55$ achieves 80.36\% (7,269 matches; RMSE 0.0823), size-agnostic multi-scale reaches 80.91\% (7,319; +0.55 pp; RMSE 0.0812), and size-adaptive multi-scale reaches 81.33\% (7,357; +0.97 pp / +88 matches; RMSE 0.0804), winning every size bin (1--5: 94.42\% to 95.63\%; 6--10: 87.63\% to 88.72\%; 11--15: 73.27\% to 73.81\%; 16--20: 60.69\% to 61.64\%) in slightly shorter runtime (469.3~s versus 482.9~s). Five repeated RTX 5090 test runs of StageCrystal (multi-scale) with seeds 52M--64M confirm $81.30\%\pm0.16\%$ MR@20 and $0.0802\pm0.0006$ RMSE@20 (Supplementary Table~10).

For StageCrystal-Flow, we screened six prior-scale schedules (F0--F5, without CFG amplification or testing $\mathrm{CFG}=0.8$) on the same 2,000 validation crystals with three-seed confirmation, locking the size-adaptive ladder F4 ($n\le 10$: $1/3/6/6/4$ draws at $\tau=0.5/0.9/1.2/1.5/1.8$; $n>10$: $2/5/7/4/2$ draws at $\tau=0.5/0.8/1.0/1.2/1.4$; three-seed validation MR@20 rising from $81.92\%\pm0.38\%$ for size-agnostic F0 to $83.02\%\pm0.50\%$), paired with the identical coordinate $(T,k)$ schedule ($n\le 10$: one $(0.8,5)$ plus 19 $(1.5,10)$; $n>10$: two $(0.8,5)$ plus 18 $(1.5,10)$). Locked checkpoints and F4 were evaluated on the held-out 7,047 remaining validation crystals and then across five pre-registered random seeds (52000000, 55000000, 58000000, 61000000, 64000000) on all 9,046 official test targets (Supplementary Note~3.8 and Supplementary Table~10).

\SIsub{2.6}{Band-gap generation sampling, noise, and dropout}

All three band-gap configurations sample 1,000 structures conditioned on 3.0~eV using temperature and top-$k$ settings from Supplementary Table~2. Dropout is disabled at inference while explicit lattice Gaussian noise remains enabled (applied only to element embeddings when FiLM is disabled). Band-gap generation runs without fixing a single sampling seed.

\SIsub{2.7}{Computational environment and parameter counts}

Primary MP-20 CSP training and inference ran on an NVIDIA GeForce RTX 5090 (Python 3.10, PyTorch 2.x). Stage-wise bottleneck diagnostics (D0--D5), $\mathrm{SPD}(3)$ flow-matching training, alternative lattice generator ablations, and five-run paired $2\times 2$ test evaluations ran uniformly on an NVIDIA GeForce RTX 5090 (PyTorch 2.11.0+cu128, CUDA 12.8, ASE 3.26.0, pymatgen 2025.6.14). Band-gap training and inference ran on an NVIDIA GeForce RTX 4060 Ti (Python 3.9, PyTorch 2.0.1, CUDA 11.8). MatterSim relaxation timings ran on an NVIDIA RTX 4090 (Supplementary Note~3.5 and Supplementary Table~4). All nine MP-20 scaling evaluations ran on an identical NVIDIA L4 stack (PyTorch 2.14.1, ASE 3.30.0, pymatgen 2026.10.24; Supplementary Note~3.6 and Supplementary Table~5). Atomic-ordering and matched-GPU multi-scale $\sigma$ tests ran on an NVIDIA GeForce RTX 5060 Ti (PyTorch 2.11.0+cu128, ASE 3.30.0, pymatgen 2026.10.24; Supplementary Notes~2.5 and~3.7, Supplementary Tables~3 and~8). Parameter totals are 65.42~M for baseline MP-20 CSP (26.68~M lattice + 38.74~M coordinate; 56.71~M without FiLM where lattice is 17.97~M), 68.10~M for StageCrystal-Flow (29.36~M flow lattice + 38.74~M coordinate; 65.06~M for Flow-S, 65.22~M for DualHead, and 94.78~M for the Hybrid complementarity case), and 41.89~M for band-gap design (Supplementary Table~1).

\SInote{Supplementary Note 3}{Structure evaluation, SUN screening, DFT verification, scaling, and flow-matching upgrade}

\SIsub{3.1}{MatterSim relaxation, energy scoring, and fixed-reference SUN criteria}

Following MatterGen\cite{mattergen}, candidates are relaxed and scored with \texttt{MatterSim-v1.0.0-1M}\cite{ms}, FIRE\cite{fire}, and ASE \texttt{ExpCellFilter}\cite{ase} to a force threshold of 0.05~eV/\AA. The fixed reference library uses the public Alex-MP set bundled with MatterGen (\texttt{reference\_MP2020correction}, 845,997 structures with MP2020-corrected DFT energies\cite{mpcorr}; owing to ICSD licensing restrictions, this public release excludes proprietary ICSD-only entries from the internal Alex-MP-ICSD set in ref.~\citenum{mattergen}). Structures with $E_{\mathrm{hull}}\le 0.1$~eV/atom count as stable; intra-batch deduplication and comparison against this fixed reference library define uniqueness and novelty. S, U, N, and SUN rates divide by 1,000 initial generations (full, w/o FiLM, and prefix variants yielded 990, 995, and 996 completed screening records, retaining unscreened items in the denominator).

\SIsub{3.2}{Static and non-self-consistent DFT band-gap verification and hit definitions}

DFT band-gap calculations use VASP 6.3.0\cite{vasp} with PAW pseudopotentials\cite{paw,vasppaw}, PBE\cite{pbe}, and Materials Project-consistent Dudarev Hubbard $U$ corrections\cite{dudarev1998,jain2011}, orchestrated via atomate2\cite{at2} with pymatgen inputs\cite{pymat}. On each MatterSim-relaxed fixed geometry, \texttt{BandStructureMaker} runs static self-consistent (\texttt{StaticSetGenerator}, \texttt{LREAL=False}) followed by uniform-$k$-mesh non-self-consistent (\texttt{NonSCFSetGenerator}) calculations, extracting band gaps from converged non-self-consistent total densities of states (falling back to static densities when unavailable). Band-gap distributions (Fig.~4a and Supplementary Fig.~2a--c) include all SUN candidates with valid DFT band gaps; in-SUN hit rates and overall yields divide by total SUN candidates and 1,000 initial generations, respectively.

\SIsub{3.3}{Updated MP database query, completeness check, and four-tier novelty classification}

All 63 target candidates from the full model were queried by reduced formula via the official MP API\cite{mpapi} against the updated Materials Project database\cite{mp} (version 2026.09.28, 271,325 inorganic materials; queried 10 November 2026), covering all 41 unique formulas and 466 non-deprecated MP reference structures. When an exact stoichiometry returned no entry, the identical chemical system was queried instead. Comparisons used \texttt{StructureMatcher} preserving element identity while allowing primitive conversion, volume scaling, and supercell matching across strict $(0.1,0.15,3^\circ)$, primary $(0.2,0.3,5^\circ)$, and loose $(0.3,0.5,10^\circ)$ tiers: Tier~1 denotes an unreported chemical system, Tier~2 a known system with an unreported stoichiometry, Tier~3 a known stoichiometry unmatched across all three tiers, and Tier~4 a loose-only match; primary-tolerance matches are listed separately (Supplementary Table~6).

\SIsub{3.4}{Selection of showcase structures, database provenance, and band-gap scale}

Figure~4c displays six candidates unmatched under primary tolerances in the updated MP database with DFT band gaps in 2.90--3.10~eV, chosen to span diverse chemistries and local coordination environments (indices and $E_{\mathrm{hull}}$ values appear in Supplementary Table~6). Database provenance auditing shows that the five known-stoichiometry systems ($\mathrm{MgTa_2O_6}$, $\mathrm{VOF_3}$, $\mathrm{BiOF}$, $\mathrm{KHS}$, and $\mathrm{Ba_2I_2O}$) all possess known phases with PBE band gaps near 3.0~eV ($\approx$2.84--3.24~eV) in both the 38,950-structure band-gap training set and MP~2026.09.28, yet none of the five showcased geometries matches any MP or Alex-MP reference entry even under the loosest tolerances $(0.3,0.5,10^\circ)$—and the space groups of $\mathrm{MgTa_2O_6}$ ($P2$), $\mathrm{KHS}$ ($Cm$), and $\mathrm{Ba_2I_2O}$ ($P\bar{1}$) are absent among all reference polymorphs—confirming that they represent new metastable polymorphs within known wide-gap chemistries.

For $\mathrm{Na_2AlFeO_4}$ (ID~365, $P\bar{1}$, VASP PBE+$U$ band gap 3.068~eV, $E_{\mathrm{hull}}=0.0468$~eV/atom), the sole candidate without an exact stoichiometry match in MP, exhaustive cross-database checking confirms zero entries across all 675,204 train/validation structures and 968,035 reference entries of Alex-MP-20, the 38,950 labeled band-gap training subset, and the full MP~2026.09.28 database (280,159 entries including deprecated records); within $\mathrm{Al\text{-}Fe\text{-}Na\text{-}O}$, both the training set and MP contain only the two bracketing stoichiometries $\mathrm{Na_4AlFe_3O_8}$ (\texttt{mp-1221220}, 2.36~eV) and $\mathrm{Na_4Al_3FeO_8}$ (\texttt{mp-1221194}, 3.42~eV). At the same time, this 1:1 stoichiometry is physically realized rather than speculative: sodium aluminoferrite is documented in powder diffraction records from metallurgical and red-mud sintering literature (ICDD PDF\#~30-1146) without reported electronic band-gap measurements, and querying the expanded online Alexandria PBE repository\cite{alex2024} (excluded from Alex-MP-20) retrieves one independent computational entry in a distinct tetragonal space group (\texttt{agm037794033}, $I\bar{4}$, 8 atoms, $E_{\mathrm{hull}}=0.0324$~eV/atom) with an indirect PBE band gap of 3.24~eV, independently corroborating our generated $P\bar{1}$ polymorph (3.068~eV).

Finally, both training labels and VASP verification consistently follow the Materials Project PBE(+$U$) protocol. Because semilocal functionals systematically underestimate experimental optical band gaps, showcased wide-gap oxides and oxyfluorides with reported optical measurements (for example, trirutile $\mathrm{MgTa_2O_6}$, experimental $\approx$4.2--4.4~eV versus MP PBE 2.84~eV; tetragonal $\mathrm{BiOF}$, experimental $\approx$3.5--3.9~eV versus MP PBE 3.13~eV) naturally map onto the $\sim$3.0~eV PBE window; targeting 3.0~eV on this scale therefore steers discovery toward wide- to ultrawide-band-gap semiconductors and insulators.

\SIsub{3.5}{MatterSim local relaxation of matched MP-20 CSP structures}

We selected the lowest-RMSE pre-relaxation candidate for each of the 7,303 matched MP-20 test targets and performed variable-cell relaxation following Supplementary Note~3.1 (\texttt{MatterSim-v1.0.0-1M}\cite{ms}, FIRE\cite{fire}, ASE \texttt{ExpCellFilter}\cite{ase}, force threshold 0.05~eV/\AA, max 500 steps), re-evaluating structures under identical strict \texttt{StructureMatcher} criteria ($\mathrm{allow\_subset}=\mathrm{False}$, minimum distance 0.5~\AA; Supplementary Table~4). All 7,303 structures completed relaxation (median 1.87~s, mean 3.04~s on RTX 4090) with 97.06\% (7,088/7,303) force convergence, narrowing the 10th--90th percentile of $V/V_{\mathrm{target}}$ from 0.883--1.219 to 0.988--1.032. Stratified by pre-relaxation RMSE, match loss concentrates sharply near the upper boundary: $[0,0.05)$ (5,481) retains 99.56\% (mean RMSE 0.0137 to 0.0094); $[0.05,0.15)$ (477) retains 94.97\% (0.0808 to 0.0392); $[0.15,0.30)$ (402) retains 66.17\% (0.2220 to 0.1243); and $[0.30,0.55)$ (943) retains 35.63\% (0.3953 to 0.3238). The 791 unmatched structures had high pre-relaxation mean RMSE 0.3701 (median 0.4103). Restricted to the 7,088 force-converged structures, match retention rises to 90.83\% (6,438/7,088) and paired mean RMSE drops 31.74\% (0.0429 to 0.0292).

\SIsub{3.6}{MP-20 parameter scaling and modular capacity allocation}

Holding crystal representation, FiLM conditioning, losses, and 200-epoch scheduling fixed, we trained three lattice sizes (\texttt{Lat\_S}: width 192, 8 layers, 6 heads, FFN 768, 7.45~M; \texttt{Lat\_Base}: 26.68~M; \texttt{Lat\_L}: 512, 12 layers, 16 heads, FFN 2048, 51.80~M) and four coordinate sizes (\texttt{Coord\_XS}: 256, 8 layers, 4 heads, FFN 512, 6.64~M; \texttt{Coord\_S}: 384, 10 layers, 6 heads, FFN 768, 18.33~M; \texttt{Coord\_Base}: 38.74~M; \texttt{Coord\_L}: 768, 16 layers, 12 heads, FFN 2048, 127.77~M; $d_{\mathrm{head}}=64$ throughout), combining them into nine configurations spanning 14.09--179.57~M (12.7-fold; compact modules reuse LR $3\times10^{-4}$, weight decay 0.02, dropout 0.10; expanded modules use LR $2\times10^{-4}$, dropout 0.15, weight decay 0.03 for \texttt{Coord\_L}). Every configuration selected checkpoints and 20-candidate $\sigma$ strictly on the 2,000 validation crystals ($\sigma=0.75$ for \texttt{Lat\_S}, $0.55$ for \texttt{Lat\_Base}, $0.45$ or $0.55$ for \texttt{Lat\_L}) before unified evaluation on all 9,046 test targets on an identical NVIDIA L4 stack (PyTorch 2.14.1, ASE 3.30.0, pymatgen 2026.10.24; Supplementary Table~5 and Supplementary Fig.~1). The 65.42~M baseline reproduces the RTX 5090 greedy MR@1 crystal for crystal (5,547/9,046, 61.32\%, RMSE 0.0510) and attains 80.39\% MR@20 (7,272/9,046, RMSE 0.0805; 0.34-pp cross-GPU random-stream difference from RTX 5090's 80.73\%).

The sweep reveals pronounced cross-module asymmetry: (1) scaling to 154.45~M and 179.57~M plateaus at 80.59\% and 80.33\% MR@20 (greedy MR@1 61.88\%, RMSE 0.0517; \texttt{Lat\_L} val L1 0.03737 versus \texttt{Lat\_Base} 0.03676), confirming a data-limited regime on 27,136 training structures; (2) compressing to 25.78~M (\texttt{Lat\_S + Coord\_S}, one-eighth of 200~M baselines) retains 79.88\% MR@20 (0.51 pp below matched-stack 65.42~M), and 14.09~M reaches 76.90\%, surpassing 200~M CrystaLLM (73.97\%)\cite{crystallm}, Mat2Seq (75.30\%)\cite{mat2}, and CGTransformer (76.43\%)\cite{cg}; (3) shrinking the lattice encoder by 72\% (26.68~M to 7.45~M) with recalibrated $\sigma$ ties 65.42~M identically at 80.39\% (7,272 hits), whereas the true capacity knee lies in the coordinate decoder between 18.33~M and 6.64~M (2.68--2.98 pp drop, RMSE rising to $\sim$0.102).

\SIsub{3.7}{Ablation of atomic ordering on MP-20}

To isolate the effect of ESG periodic-graph ordering\cite{cg}, we ran a controlled single-variable ablation on the 45.01~M \texttt{Lat\_Base + Coord\_S} configuration sharing identical MP-20 splits, Niggli cells (max parameter difference $<3\times10^{-13}$), atomic-number-sorted formulas, origin anchoring, 50\% translation augmentation, and pretrained \texttt{Lat\_Base} (epoch 189), replacing ESG sorting only with stable atomic-number sorting preserving raw CIF site order within each element (altering coordinate sequences for 82.54\% of training and 82.39\% of validation crystals). Under identical 200-epoch training (both selecting epoch 200), ESG lowers minimum validation cross-entropy from 1.487 (perplexity 4.43, epoch 30) to 1.298 (perplexity 3.66, epoch 35; $-17.4\%$ perplexity) and improves every test metric across all 9,046 targets (Supplementary Table~8): greedy MR@1 rises from 58.73\% to 60.90\% (+2.17 pp; RMSE 0.0587 to 0.0513, $-12.6\%$); low-perturbation MR@1 rises from 58.06\% to 60.35\% (+2.29 pp; RMSE 0.0649 to 0.0539, $-16.9\%$); and MR@20 rises from 79.31\% (7,174 hits) to 80.27\% (7,261 hits; +0.96 pp; RMSE 0.0984 to 0.0859, $-12.7\%$). ESG and raw-CIF runs used an L4 and RTX 5060 Ti, respectively; because greedy MR@1 is crystal-for-crystal deterministic across GPUs and MR@20 cross-GPU drift is $\sim$0.3 pp, these gains far exceed hardware variance. Even without ESG, the 45.01~M staged model still achieves 79.31\% MR@20, well above 200~M monolithic baselines (73.97\%--76.43\%), confirming that staged decoupling drives primary coverage while ESG sharpens single-shot accuracy and geometric precision.

\SIsub{3.8}{Stage-wise bottleneck attribution, SPD(3) flow-matching upgrade, and complementarity analysis}

\noindent\textbf{(1) Validation-set stage-wise bottleneck diagnostics (D0--D5).} Without touching the test set, we ran six controlled diagnostics on the 2,000 atom-count-stratified validation crystals (499, 616, 441, and 444 crystals for 1--5, 6--10, 11--15, and 16--20 atoms; Supplementary Table~9 and Fig.~3b; probes D1--D3 and D5 are diagnostic only and never used in testing):
\begin{itemize}
\item \textbf{D5 (100-bin quantization reconstruction):} Encoding reference fractional coordinates via $\lfloor 100u_j\rfloor/100$ and reconstructing under ground-truth lattices recovers 1,995/2,000 crystals (99.75\%, mean RMSE 0.0106), reaching 100.0\% on 1--5 and 16--20 atoms (99.51\% on 6--10; 99.55\% on 11--15), ruling out discrete coordinate vocabulary loss.
\item \textbf{D0 versus D1 (ground-truth lattice probe under matched sampling):} Freezing the baseline 65.42~M coordinate weights (ep170) and holding coordinate sampling fixed while swapping predicted lattices for reference lattices elevates validation MR@20 from 80.85\% (1,617/2,000) to 90.60\% (1,812/2,000; +9.75 pp) under the size-adaptive scheme, rescuing 221/383 failures (57.70\%; 83.33\% on 1--10 atoms and 49.13\% on 11--20 atoms; 26 prior hits flip due to sampling stream), lifting 16--20 atoms from 61.04\% to 77.70\% (+16.66 pp). Uniform sampling ($T=1.5,k=10$) shows an identical jump from 80.30\% to 90.70\% (+10.40 pp, rescuing 233/394 or 59.14\%; 16--20 atoms +16.44 pp).
\item \textbf{D2, D3, and D4 (cell-shape error, prefix sensitivity, and cluster diversity):} Placing ground-truth fractional coordinates into predicted lattices (D2) achieves 91.60\% MR@20 (RMSE 0.0151, implicitly assuming aligned basis/axis ordering); under minimum combined shape error, D0 hits have median relative length and angle errors of 0.54\% and $0.41^\circ$, versus 6.17\% and $6.93^\circ$ for failures (11--20 atoms: 0.62\%/$0.51^\circ$ versus 5.71\%/$6.50^\circ$). Cross-tabulating D0 multi-scale failures (initial seed, 367 failures) shows 111 rescued by both D1 ($T=1.5$) and D2, 101 by D1 alone, 116 by D2 alone, and 39 by neither, confirming tight lattice--coordinate coupling with lattice error as the upstream amplifier. Supplying a three-atom ground-truth coordinate prefix (D3) raises validation MR@20 only modestly from 81.65\% to 83.90\% (+2.25 pp). Greedy \texttt{StructureMatcher} clustering across 400 stratified targets (D4) shows 100 failed 11--20-atom targets forming 15.49 distinct clusters across 19.15 valid candidates (80.9\% unique clusters versus 9.81/19.40 or 51.3\% for hits), ruling out coordinate mode collapse.
\end{itemize}

\noindent\textbf{(2) $\mathrm{SPD}(3)$ flow-matching hot-swap and $2\times 2$ five-run paired test verification.} Across the 7,047 remaining validation crystals excluded from F0--F5 selection, swapping L1-FiLM for $\mathrm{SPD}(3)$ flow matching (ep30 EMA) boosts the tight cell-shape coverage proxy (best candidate simultaneously within $<3\%$ relative length error and $<3^\circ$ mean angle error) from 65.02\% to 76.63\% (11--20 atoms: 58.14\% to 68.64\%) and cuts median angle error from $0.60^\circ$ to $0.31^\circ$ (11--20 atoms: $1.01^\circ$ to $0.48^\circ$), lifting 7,047-crystal validation MR@20 from 81.52\% to 82.60\% (82.72\% with SWA). On all 9,046 official test targets, five pre-registered paired runs of the $2\times 2$ matrix (L1-FiLM multi-scale / Flow F4 $\times$ Coord ep170 / 3-checkpoint SWA; strict $K=20$ per run; Supplementary Table~10 and Fig.~3c--e) establish:
\begin{itemize}
\item \textbf{Additive main effects and significance:} Five-run MR@20 means $\pm$ s.d.\ are $81.30\%\pm0.16\%$ (Orig+ep170), $81.70\%\pm0.12\%$ (Orig+SWA), $81.90\%\pm0.21\%$ (Flow+ep170), and $82.18\%\pm0.12\%$ (Flow+SWA, StageCrystal-Flow; individual runs 82.04\%, 82.08\%, 82.29\%, 82.31\%, and 82.20\%, 5/5 above 82.0\%). Every main-effect contrast wins 5/5 paired runs significantly: frozen-coordinate Flow swap gains $+0.60\pm0.32$ pp (two-sided paired $t$-test $p=0.014$; crystal-level $p=0.011$); Flow on top of SWA gains $+0.49\pm0.22$ pp ($p=0.0078$); Flow+SWA over Orig+ep170 gains $+0.89\pm0.24$ pp ($p=0.0012$, crystal-level $p=1.9\times10^{-4}$, majority-vote McNemar $p=0.048$); and the $2\times 2$ interaction is non-significant ($I=-0.115\pm0.246$ pp, $p=0.354$), confirming independent additive gains. Deterministic greedy MR@1 likewise rises from 61.32\% (RMSE 0.0510) to 62.09\% (0.0491, $p=0.022$) for Flow+ep170 and 62.26\% (0.0472, $p=0.0093$) for Flow+SWA.
\item \textbf{Large-cell gains and paired common-hit precision:} Flow+SWA gains concentrate in 11--15 (+2.13 pp, $p=1.8\times10^{-4}$) and 16--20 (+3.22 pp, $p=0.0014$, crystal-level $p=1.7\times10^{-8}$) atoms, reaching $69.81\%\pm0.28\%$ across 11--20 atoms (+2.69 pp, $p=9.1\times10^{-12}$), with a $-0.91$ pp trade-off in 6--10 atoms ($p=0.024$). On the $\sim$6,910 test crystals matched by both models per run, Flow+SWA cuts paired normalized RMSD from $0.0667\pm0.0008$ to $0.0542\pm0.0004$ ($-18.75\%$, $p=3.4\times10^{-6}$; frozen coordinates $-17.38\%$, $p=6.4\times10^{-6}$), dropping 29.6\%, 22.4\%, 16.6\%, and 10.2\% across the four size bins.
\item \textbf{Positive-definiteness, runtime, and SMACT sensitivity:} Across 904,600 generated lattices (five runs), $\mathrm{SPD}(3)$ flow matching achieves 100.0000\% positive-definite metric tensors and 0.000\% elongated cells ($>140$~\AA), with median cell volume 157.95~\AA$^3$ (P5--P95: 52.2--474.0~\AA$^3$) and median angle $89.92^\circ$ (L1-FiLM: 99.984\% positive-definite, median volume 179.4~\AA$^3$). On RTX 5090 per 9,046-target run (180,920 candidates), reusing one encoder pass across 20 flow trajectories reduces lattice generation to 4.44~s (versus 7.48~s for L1-FiLM), giving 99.6--100.3~s total GPU generation (versus 102.7--103.3~s) plus 131.7~s CPU matching (versus 110.7~s). Applying a DiffCSP-style SMACT composition-validity mask (8,245/9,046 passing targets, denominator retained as 9,046) yields 74.52\%, 74.86\%, 75.15\%, and 75.38\% MR@20 (greedy MR@1: 56.18\% to 57.13\%), fully preserving gain directions and magnitudes.
\end{itemize}

\noindent\textbf{(3) Alternative lattice generators and dual-lattice complementarity case study.} Supplementary Table~11 documents all alternative first-stage architectures without selective reporting: (a) \textbf{Mixture density network (\texttt{Lat\_MDN}, 26.91~M / 65.66~M total)} in standardized log-Euclidean space yields only $81.47\%\pm0.36\%$ three-seed validation MR@20 (versus $81.28\%\pm0.20\%$ baseline), showing weaker expressivity than continuous flow matching; (b) \textbf{Compact flow model (\texttt{StageCrystal-Flow-S} / Lean9, 26.32~M / 65.06~M total)} narrows velocity width to 256 with tighter regularization (dropout 0.20/0.15, weight decay 0.06, target noise 0.025) and still reaches 81.84\% test MR@20 (RMSE 0.0687 with SWA; 81.78\%/0.0705 with ep170; 82.80\% on 7,047 val, paired McNemar $p=0.518$ versus flagship v1), proving gains do not stem from the 4.1\% parameter increase; (c) \textbf{Shared-encoder dual-head model (\texttt{DualHead}, 26.47~M / 65.22~M total)} jointly optimizes $\mathcal{L}_{\mathrm{FM}}+5\mathcal{L}_{\mathrm{L1}}$ atop one 9-layer FiLM encoder—an informative negative result where its flow head reaches the highest greedy MR@1 (62.98\%, RMSE 0.0498) and exploratory 16--20-atom MR@20 (66.45\%, 11--20 at 70.17\%), yet flow generalization degrades after epoch 35 while the L1 head converges through epoch 90, pulling 1--10-atom coverage down to 94.65\%/86.84\% and limiting overall MR@20 to 81.63\% (flow head) and 81.49\% (10+10 dual head); and (d) \textbf{Dual-lattice complementarity case (\texttt{StageCrystal-Hybrid}, 94.78~M)} draws 10 lattices each from the independent L1-FiLM (26.68~M) and $\mathrm{SPD}(3)$ flow-matching (29.36~M) generators sharing one coordinate decoder (38.74~M) within the exact 20-candidate budget, combining 6--10-atom coverage (90.81\%) with 11--20-atom precision (70.50\%) to reach 83.42\% (ep170, RMSE 0.0741) and 83.64\% (SWA, 7,566/9,046, RMSE 0.0715; McNemar $p=6.47\times10^{-9}$ versus Flow+SWA and $p=3.47\times10^{-13}$ versus Orig+ep170; SMACT-masked 76.69\%). Listed with an asterisk in Table~1 as a modular complementarity case study distinct from single models, this result identifies a concrete target for future single-generator unification.

\clearpage
\SIpart{si-algorithms}{Supplementary Algorithms}

\par\addvspace{8pt}\noindent\begin{minipage}{\linewidth}
\SIcaption{Supplementary Algorithm 1}{Independent module training}{alg-1}
{\SItablefont\setlength{\tabcolsep}{4pt}\noindent\begin{tabularx}{\linewidth}{@{}l>{\raggedright\arraybackslash}X@{}}
\toprule
Step & Inputs, supervision targets, and parameter updates \\
\midrule
Input & Reference composition $A$, lattice $L_{\mathrm{ref}}$, fractional coordinates $X$, and optional property $y$. \\
1 & Initialize module parameters and AdamW optimizer; set epoch schedule per Supplementary Table~12. \\
2 & Train composition, lattice, and coordinate modules in separate loops. Composition module reads $y$ and element prefix to predict the next element or EOS (cross-entropy). \\
 & Lattice module reads $A$ and optional $y$: the regression variant minimizes mean L1 error on six normalized lattice parameters, whereas the $\mathrm{SPD}(3)$ flow-matching variant minimizes conditional velocity MSE in standardized log-Euclidean metric space and updates EMA weights. \\
 & Coordinate module reads $A$, $L_{\mathrm{ref}}$, and optional $y$, quantizes randomly translated coordinates, and predicts the next component bin via teacher forcing (masked cross-entropy). \\
3 & Zero gradients, backpropagate module loss, clip gradients, update weights, and step cosine learning-rate schedule per epoch. \\
Output & Save validation-selected (CSP) or final-epoch (band-gap) checkpoints per Supplementary Note~2.4. \\
\bottomrule
\end{tabularx}\par}
\end{minipage}\par

\par\addvspace{12pt}\noindent\begin{minipage}{\linewidth}
\SIcaption{Supplementary Algorithm 2}{Dependency-ordered crystal generation}{alg-2}
{\SItablefont\setlength{\tabcolsep}{4pt}\noindent\begin{tabularx}{\linewidth}{@{}l>{\raggedright\arraybackslash}X@{}}
\toprule
Step & Conditioning inputs and generated outputs \\
\midrule
Input & Given unit-cell composition $A$ (CSP) or target property $y$ (band-gap design); task checkpoints and sampling parameters from Supplementary Table~2. \\
1 & For band-gap design, sample elements autoregressively from BOS using temperature and top-$k$ until EOS or length cap to obtain $A$. For CSP, use the given $A$ directly. \\
2 & Feed $A$ and optional $y$ into the lattice encoder with dropout disabled. The regression head injects Gaussian noise $\sigma$ into element embeddings and enabled FiLM coefficients to regress and unnormalize $L_{\mathrm{pred}}$; the $\mathrm{SPD}(3)$ flow-matching head encodes $A$ once and integrates $y_0=\tau\epsilon$ ($y_0=0$ for single-candidate deterministic decoding) over 32 Heun/Euler steps followed by $\exp(\log G)$ to recover strictly positive-definite $L_{\mathrm{pred}}$. \\
3 & Let $n$ be the atom count. Conditioned on $A$, $L_{\mathrm{pred}}$, and optional $y$, sample $3n$ coordinate bins autoregressively from BOS. \\
Output & Reconstruct $u_j = x_j/100$, reshape into $n\times 3$ fractional matrix $X$, and assemble crystal $(A, L_{\mathrm{pred}}, X)$ for CSP matching or SUN screening. \\
\bottomrule
\end{tabularx}\par}
\end{minipage}\par

\clearpage
\SIpart{si-tables}{Supplementary Tables}

\par\addvspace{8pt}\noindent\begin{minipage}{\linewidth}
\SIcaption{Supplementary Table 1}{Architectural configurations across tasks and modules}{tab-1}
{\SItablefont\setlength{\tabcolsep}{3pt}\noindent\begin{tabular*}{\linewidth}{@{}l@{\extracolsep{\fill}}rrrrrr@{}}
\toprule
Task and module & Width & Layers & Heads & FFN width & Cond. dim & Params (M) \\
\midrule
CSP lattice (L1-FiLM / w/o FiLM) & 384 & 10 & 12 & 1536 & 0 & 26.68 / 17.97 \\
CSP lattice ($\mathrm{SPD}(3)$ flow) & 384 & 9+4$^*$ & 12 & 1536 & 0 & 29.36 \\
CSP coordinate & 512 & 12 & 8 & 1024 & 0 & 38.74 \\
Band-gap composition & 256 & 8 & 8 & 1024 & 1 & 6.47 \\
Band-gap lattice & 384 & 10 & 12 & 1536 & 1 & 26.68 \\
Band-gap coordinate (cross-attention) & 256 & 8 & 8 & 512 & 1 & 8.74 \\
Band-gap coordinate (prefix) & 256 & 8 & 8 & 512 & 1 & 6.70 \\
\bottomrule
\end{tabular*}\par}
\SItabnote{Parameter counts report total trainable parameters upon instantiation (1~M = $10^6$). Sequence capacity is 80 for composition, lattice, and cross-attention coordinate modules on MP-20 and Alex-MP-20 (accommodating up to 20 atoms, i.e., at most 60 coordinate tokens). The prefix coordinate ablation concatenates condition and coordinate tokens into one sequence of capacity 160; its 6.70~M count excludes bypassed cross-attention sublayers. Per-head attention dimension $d_{\mathrm{head}}$ is 64 in all coordinate modules; each lattice encoder layer contains two 2-layer FiLM MLPs of hidden width 512. $^*$The $\mathrm{SPD}(3)$ flow-matching lattice module combines a 9-layer bidirectional FiLM encoder with four width-384 AdaLN-Zero velocity MLP blocks, totaling 68.10~M when paired with the 38.74~M coordinate decoder.}
\end{minipage}\par

\par\addvspace{12pt}\noindent\begin{minipage}{\linewidth}
\SIcaption{Supplementary Table 2}{Inference sampling parameters across tasks}{tab-2}
{\SItablefont\setlength{\tabcolsep}{3.5pt}\noindent\begin{tabular*}{\linewidth}{@{}l@{\extracolsep{\fill}}ccc@{}}
\toprule
Setting & Comp. $T/k$ & Coord. $T/k$ & Lattice noise $\sigma$ / prior $\tau$ \\
\midrule
CSP, single-candidate (greedy) & Given & 0.1 / 1 & 0.00 \\
CSP, single-candidate (low-perturbation) & Given & 0.8 / 5 & 0.05 \\
CSP, 20-candidate (L1-FiLM, uniform $\sigma$) & Given & 1.5 / 10 & 0.55 \\
CSP, 20-candidate (multi-scale $\sigma$) & Given & 0.8/5 and 1.5/10 & Size-adaptive ladder$^\dagger$ \\
CSP, single-candidate (Flow deterministic) & Given & 0.1 / 1 & $y_0=0$ (32-step ODE) \\
CSP, 20-candidate (Flow, F4 ladder) & Given & 0.8/5 and 1.5/10 & Size-adaptive $\tau$ ladder$^\ddagger$ \\
CSP, 20-candidate (w/o FiLM tuned) & Given & 1.5 / 10 & 1.30 \\
Band-gap, all three variants & 1.2 / 5 & 0.8 / 5 & 0.05 \\
\bottomrule
\end{tabular*}\par}
\SItabnote{Dropout is disabled during inference in all settings. In the regression baseline, $\sigma$ is the Gaussian noise standard deviation added to element embeddings and enabled FiLM coefficients. $^\dagger$L1-FiLM size-adaptive ladder within 20 candidates: $n\le 10$ uses $1\times(0.8,5,0.05)$ plus $3/6/6/4\times(1.5,10,\sigma)$ at $\sigma=0.35/0.55/0.80/1.00$; $n>10$ uses $2\times(0.8,5,0.05)$ plus $6/8/4\times(1.5,10,\sigma)$ at $\sigma=0.35/0.55/0.80$. $^\ddagger$StageCrystal-Flow F4 prior-scale ladder ($\mathrm{CFG}=1.0$, 31 Heun + 1 Euler steps): $n\le 10$ uses $1/3/6/6/4$ draws at $\tau=0.5/0.9/1.2/1.5/1.8$; $n>10$ uses $2/5/7/4/2$ draws at $\tau=0.5/0.8/1.0/1.2/1.4$, paired with the identical coordinate $(T,k)$ schedule.}
\end{minipage}\par

\par\addvspace{14pt}\noindent\begin{minipage}{\linewidth}
\SIcaption{Supplementary Table 3}{Validation-set sensitivity scan and matched-GPU multi-scale $\sigma$ verification on MP-20}{tab-3}
{\SItablefont\renewcommand{\arraystretch}{1.02}\setlength{\tabcolsep}{2.5pt}\noindent\begin{tabular*}{\linewidth}{@{}l@{\extracolsep{\fill}}cccrrr@{}}
\toprule
Model and sweep axis & top-$k$ & Lattice noise $\sigma$ & Temp. $T$ & Matches & MR@20 (\%) & RMSE@20 \\
\midrule
Full model, varying $\sigma$ & 10 & 0.15 & 0.8 & 1,466 & 73.30 & 0.0594 \\
 & 10 & 0.20 & 1.0 & 1,501 & 75.05 & 0.0589 \\
 & 10 & 0.25 & 1.5 & 1,531 & 76.55 & 0.0657 \\
 & 10 & 0.30 & 1.2 & 1,541 & 77.05 & 0.0635 \\
 & 10 & 0.35 & 1.5 & 1,562 & 78.10 & 0.0676 \\
 & 10 & 0.45 & 1.5 & 1,605 & 80.25 & 0.0765 \\
 & 10 & \textbf{0.55} & \textbf{1.5} & \textbf{1,615} & \textbf{80.75} & \textbf{0.0797} \\
 & 10 & 0.70 & 1.5 & 1,574 & 78.70 & 0.0838 \\
 & 10 & 0.90 & 2.0 & 1,535 & 76.75 & 0.1096 \\
\addlinespace[3pt]
Full model, varying $T, k$ & 10 & 0.55 & 2.0 & 1,608 & 80.40 & 0.0809 \\
 & 20 & 0.55 & 2.0 & 1,602 & 80.10 & 0.0848 \\
\addlinespace[3pt]
w/o FiLM, varying $\sigma$ & 10 & 0.35 & 1.5 & 1,417 & 70.85 & 0.0597 \\
 & 10 & 0.55 & 1.5 & 1,466 & 73.30 & 0.0661 \\
 & 10 & 0.75 & 1.5 & 1,499 & 74.95 & 0.0688 \\
 & 10 & 1.00 & 1.5 & 1,518 & 75.90 & 0.0677 \\
 & 10 & \textbf{1.30} & \textbf{1.5} & \textbf{1,536} & \textbf{76.80} & \textbf{0.0736} \\
 & 10 & 1.60 & 1.5 & 1,516 & 75.80 & 0.0787 \\
 & 10 & 2.00 & 1.5 & 1,465 & 73.25 & 0.0856 \\
\addlinespace[3pt]
\multicolumn{7}{l}{\textit{Matched-GPU 9,046-test verification (65.42~M checkpoints, RTX 5060 Ti, exact 20 candidates)}} \\
Uniform baseline $\sigma=0.55$ & 10 & 0.55 & 1.5 & 7,269 & 80.36 & 0.0823 \\
Multi-scale ladder (size-agnostic) & 5/10 & 0.05--1.00 & 0.8/1.5 & 7,319 & 80.91 & 0.0812 \\
\textbf{Size-adaptive multi-scale ladder} & \textbf{5/10} & \textbf{Size-tiered} & \textbf{0.8/1.5} & \textbf{7,357} & \textbf{81.33} & \textbf{0.0804} \\
\bottomrule
\end{tabular*}\par}
\SItabnote{All scans were conducted on 2,000 MP-20 validation crystals stratified by atom count, with dropout disabled and strict matching criteria ($\mathrm{allow\_subset}=\mathrm{False}$, minimum distance 0.5~\AA). Applying validation-selected parameters to the full test set (9,046 targets) yields 80.73\% (7,303/9,046; RMSE 0.0816) for the full model ($k=10,\sigma=0.55,T=1.5$), and 72.54\% (6,562/9,046; RMSE 0.0653) at $\sigma=0.55$ versus 76.40\% (6,911/9,046; RMSE 0.0751) at $\sigma=1.30$ for w/o FiLM.}
\end{minipage}\par

\par\addvspace{14pt}\noindent\begin{minipage}{\linewidth}
\SIcaption{Supplementary Table 4}{MatterSim local relaxation of matched MP-20 CSP structures}{tab-4}
{\SItablefont\setlength{\tabcolsep}{2pt}\noindent\begin{tabular*}{\linewidth}{@{}l@{\extracolsep{\fill}}cccccc@{}}
\toprule
Dataset & \shortstack{Relaxed\\(paired)} & \shortstack{Pre-relax\\RMSE} & \shortstack{Post-relax\\RMSE} & \shortstack{RMSE\\change} & \shortstack{Match\\retention (\%)} & \shortstack{Mean time\\(s/struct)} \\
\midrule
MP-20 (20 cand.) & 7,303 (6,512) & 0.0466 & 0.0324 & $-$0.0142 ($-$30.51\%) & 89.17 & 3.04 \\
\bottomrule
\end{tabular*}\par}
\SItabnote{Parentheses give paired structures matched both before and after relaxation; pre- and post-relaxation RMSE values are computed over paired structures (all 7,303 matched structures had pre-relaxation mean RMSE 0.0816; the 791 structures losing match had pre-relaxation mean RMSE 0.3701; paired median RMSE drops from 0.0148 to 0.0067). Timing was measured on an NVIDIA RTX 4090 (Supplementary Note~3.5).}
\end{minipage}\par

\par\addvspace{14pt}\noindent\begin{minipage}{\linewidth}
\SIcaption{Supplementary Table 5}{Parameter scaling across a 12.7-fold size span on MP-20 (9,046 test crystals)}{tab-5}
{\fontsize{7.4}{10.0}\selectfont\renewcommand{\arraystretch}{1.12}\setlength{\tabcolsep}{1.5pt}\noindent\begin{tabular*}{\linewidth}{@{}l@{\extracolsep{\fill}}rccccr@{}}
\toprule
Lat + Coord & \shortstack{Params\\(M)} & \shortstack{Selected\\$T/k/\sigma$} & \shortstack{Greedy @1\\MR\%/RMSE} & \shortstack{Low-pert. @1\\MR\%/RMSE} & \shortstack{Selected @20\\MR\%/RMSE} & \shortstack{@20\\hits} \\
\midrule
S + XS & 14.09 & 1.5/10/0.75 & 58.29/0.0554 & 56.94/0.0630 & 76.90/0.1030 & 6,956 \\
S + S & 25.78 & 1.5/10/0.75 & 60.55/0.0550 & 60.10/0.0569 & 79.88/0.0857 & 7,226 \\
Base + XS & 33.32 & 1.5/10/0.55 & 58.52/0.0539 & 57.56/0.0630 & 77.59/0.1004 & 7,019 \\
Base + S & 45.01 & 1.5/10/0.55 & 60.90/0.0513 & 60.35/0.0539 & 80.27/0.0859 & 7,261 \\
S + Base & 46.19 & 1.5/10/0.75 & 60.62/0.0513 & 60.13/0.0533 & 80.39/0.0835 & 7,272 \\
\textbf{Base + Base (Ref.)} & \textbf{65.42} & \textbf{1.5/10/0.55} & \textbf{61.32/0.0510} & \textbf{60.96/0.0533} & \textbf{80.39/0.0805} & \textbf{7,272} \\
L + Base & 90.54 & 1.5/10/0.45 & 61.67/0.0517 & 61.42/0.0534 & 79.56/0.0774 & 7,197 \\
Base + L & 154.45 & 1.5/10/0.55 & 61.15/0.0497 & 60.97/0.0530 & 80.59/0.0803 & 7,290 \\
L + L & 179.57 & 2.0/10/0.55 & 61.88/0.0517 & 61.62/0.0557 & 80.33/0.0829 & 7,267 \\
\bottomrule
\end{tabular*}\par}
\SItabnote{All nine combinations were evaluated on an identical NVIDIA L4 software stack (PyTorch 2.14.1, ASE 3.30.0, pymatgen 2026.10.24) under strict matching criteria ($\mathrm{allow\_subset}=\mathrm{False}$, minimum distance 0.5~\AA) with dropout disabled; single-candidate greedy and low-perturbation settings are $(0.1,1,0)$ and $(0.8,5,0.05)$. Exact module sizes and validation-selected epochs: \texttt{Lat\_S} 7.45~M (epoch 200, val L1 0.03781), \texttt{Lat\_Base} 26.68~M (epoch 189, val L1 0.03676), \texttt{Lat\_L} 51.80~M (epoch 191, val L1 0.03737); \texttt{Coord\_XS} 6.64~M (epoch 170), \texttt{Coord\_S} 18.33~M (epoch 200), \texttt{Coord\_Base} 38.74~M (epoch 170), \texttt{Coord\_L} 127.77~M (epoch 170). On the RTX 5090 run reported in Table~1, the 65.42~M baseline attains 61.32\% greedy (5,547), 61.01\% low-perturbation (5,519), and 80.73\% MR@20 (7,303, RMSE 0.0816).}
\end{minipage}\par

\clearpage
\SIcaption{Supplementary Table 6}{DFT band gaps and Materials Project novelty re-verification for the 63 target candidates}{tab-6}
{\footnotesize\noindent Index corresponds to the initial generation ID of the full model; asterisks mark the six structures displayed in Fig.~4c. Tiers~1--4 contain 0, 1, 51, and 10 structures, respectively, with 1 additional primary-tolerance match. Distinct indices sharing a formula represent distinct polymorphs surviving intra-batch uniqueness filtering. $E_{\mathrm{hull}}$ is the MatterSim energy above the fixed reference hull; MP match IDs report the corresponding \texttt{material\_id} field (``---'' indicates no match).\par}
{\SItablefont\setlength{\LTleft}{0pt}\setlength{\LTright}{0pt}\begin{longtable}{@{\extracolsep{\fill}}r l r r l l@{}}
\toprule ID & Formula & Band gap (eV) & $E_{\mathrm{hull}}$ (eV/atom) & Tier & MP match ID \\
\midrule\endfirsthead
\multicolumn{6}{@{}l}{\footnotesize Supplementary Table 6 (continued)}\\
\toprule ID & Formula & Band gap (eV) & $E_{\mathrm{hull}}$ (eV/atom) & Tier & MP match ID \\
\midrule\endhead
\midrule\multicolumn{6}{r@{}}{\footnotesize Continued on next page}\\\endfoot
\bottomrule\endlastfoot
3 & LiFeF$_{4}$ & 3.161 & 0.0693 & 3 & --- \\
22 & RbHS & 2.829 & 0.0189 & 4 & mp-676290 \\
32 & Mn$_{2}$P$_{2}$O$_{7}$ & 3.128 & 0.0907 & 3 & --- \\
34 & Sr$_{3}$LaNb$_{3}$O$_{12}$ & 2.898 & 0.0743 & 3 & --- \\
35 & MgTa$_{2}$O$_{6}$ & 2.883 & 0.0642 & 4 & mp-1048795 \\
40 & NaVO$_{3}$ & 2.795 & 0.0592 & 4 & mp-19083 \\
47 & NaHO & 2.886 & 0.0433 & 4 & mp-625051 \\
49 & LiMnF$_{3}$ & 3.222 & 0.0311 & 3 & --- \\
68$^{*}$ & MgTa$_{2}$O$_{6}$ & 2.911 & 0.0879 & 3 & --- \\
80 & SO$_{2}$ & 3.039 & 0.0445 & 4 & mp-27726 \\
96 & Na$_{2}$TiSiO$_{5}$ & 2.810 & 0.0527 & 4 & mp-6138 \\
107 & Li$_{2}$Mn$_{3}$F$_{8}$ & 3.089 & 0.0562 & 4 & mp-769630 \\
116 & LiMnF$_{3}$ & 3.236 & 0.0829 & 3 & --- \\
173 & Zr$_{2}$Ti(PbO$_{3}$)$_{3}$ & 2.898 & 0.0888 & 3 & --- \\
186 & LiMnF$_{3}$ & 3.038 & 0.0691 & 3 & --- \\
190 & Li$_{6}$WO$_{6}$ & 3.080 & 0.0915 & 3 & --- \\
218 & Cs$_{2}$W(OF$_{2}$)$_{2}$ & 3.180 & 0.0210 & 4 & mp-1226138 \\
226 & RbHS & 2.835 & 0.0509 & 3 & --- \\
235 & LiH$_{2}$N & 2.917 & 0.0488 & 3 & --- \\
236 & SbOF & 3.054 & 0.0934 & 3 & --- \\
251 & KHO & 2.982 & 0.0151 & 3 & --- \\
267 & NaHS & 2.806 & 0.0511 & 3 & --- \\
328 & Li$_{3}$VOF$_{5}$ & 2.884 & 0.0937 & 3 & --- \\
343 & AsHPbO$_{4}$ & 3.132 & 0.0642 & 3 & --- \\
362$^{*}$ & KHS & 2.929 & 0.0487 & 3 & --- \\
365$^{*}$ & Na$_{2}$AlFeO$_{4}$ & 3.068 & 0.0468 & 2 & --- \\
393$^{*}$ & Ba$_{2}$I$_{2}$O & 2.957 & 0.0365 & 3 & --- \\
419 & VF$_{5}$ & 3.238 & 0.0352 & 3 & --- \\
426 & TlBi$_{2}$Cl$_{7}$ & 3.219 & 0.0600 & 3 & --- \\
454 & LiMnF$_{3}$ & 3.050 & 0.0792 & 3 & --- \\
455$^{*}$ & VOF$_{3}$ & 3.075 & 0.0091 & 3 & --- \\
456 & BiOF & 2.835 & 0.0144 & Primary match & mp-23074 \\
469 & HgCl$_{2}$ & 3.070 & 0.0030 & 3 & --- \\
497 & NaHS & 3.009 & 0.0413 & 3 & --- \\
501 & NaVO$_{3}$ & 2.853 & 0.0528 & 3 & --- \\
508 & LiNdTi$_{2}$O$_{6}$ & 2.992 & 0.0976 & 3 & --- \\
521 & HgCl$_{2}$ & 3.119 & 0.0043 & 3 & --- \\
523 & VF$_{5}$ & 2.794 & 0.0342 & 3 & --- \\
548 & LiMnPO$_{4}$ & 2.927 & 0.0998 & 3 & --- \\
550 & LiFeF$_{3}$ & 3.192 & 0.0646 & 4 & mp-761166 \\
553 & LiHS & 2.954 & 0.0600 & 3 & --- \\
557$^{*}$ & BiOF & 3.088 & 0.0987 & 3 & --- \\
562 & LiFeF$_{3}$ & 3.178 & 0.0553 & 3 & --- \\
563 & VOF$_{3}$ & 2.888 & 0.0438 & 3 & --- \\
569 & LiMnF$_{3}$ & 2.806 & 0.0816 & 3 & --- \\
629 & MgMn$_{2}$(PO$_{4}$)$_{2}$ & 2.931 & 0.0613 & 3 & --- \\
641 & LiFeSiO$_{4}$ & 2.919 & 0.0532 & 3 & --- \\
663 & LiH$_{2}$N & 2.823 & 0.0636 & 3 & --- \\
665 & Mo(HO$_{2}$)$_{2}$ & 2.858 & 0.0578 & 3 & --- \\
685 & NaBi(MoO$_{4}$)$_{2}$ & 3.001 & 0.0380 & 3 & --- \\
692 & NaNiPO$_{4}$ & 3.189 & 0.0564 & 3 & --- \\
694 & Li$_{2}$Ni(WO$_{4}$)$_{2}$ & 2.889 & 0.0939 & 3 & --- \\
742 & MgTa$_{2}$O$_{6}$ & 2.798 & 0.0481 & 3 & --- \\
798 & MgTa$_{2}$O$_{6}$ & 2.781 & 0.0680 & 3 & --- \\
835 & Li$_{4}$FeSi$_{2}$O$_{7}$ & 3.044 & 0.0691 & 3 & --- \\
843 & KHS & 2.841 & 0.0148 & 3 & --- \\
886 & Li$_{3}$VOF$_{5}$ & 2.750 & 0.0460 & 3 & --- \\
888 & Ba$_{2}$As$_{6}$O$_{11}$ & 2.845 & 0.0883 & 3 & --- \\
926 & LiCrO$_{2}$ & 2.959 & 0.0971 & 4 & mp-753227 \\
933 & NaBi(MoO$_{4}$)$_{2}$ & 2.793 & 0.0622 & 3 & --- \\
947 & LiFeF$_{3}$ & 3.082 & 0.0759 & 3 & --- \\
973 & NaHS & 3.041 & 0.0224 & 3 & --- \\
978 & NaVO$_{3}$ & 2.787 & 0.0906 & 3 & --- \\
\end{longtable}}
{\footnotesize\noindent Space groups shown in Fig.~4c are identified at 0.10~\AA{} length tolerance and $5^\circ$ angle tolerance via Spglib\cite{pymat,spg}.\par}

\par\addvspace{12pt}\noindent\begin{minipage}{\linewidth}
\SIcaption{Supplementary Table 7}{Sensitivity of band-gap-guided discovery to target window width}{tab-7}
{\SItablefont\setlength{\tabcolsep}{4pt}\noindent\begin{tabularx}{\linewidth}{@{}>{\raggedright\arraybackslash}Xrrr@{}}
\toprule
Model & $\pm0.25$ eV & $\pm0.50$ eV & $\pm1.00$ eV \\
\midrule
StageCrystal & 63 & 102 & 134 \\
StageCrystal (w/o FiLM) & 43 & 91 & 131 \\
StageCrystal (w/o cross-attention) & 32 & 51 & 87 \\
\bottomrule
\end{tabularx}\par}
\SItabnote{Counts of SUN candidates whose valid VASP DFT band gaps fall within acceptance windows centered at 3.0~eV per 1,000 initial generations.}
\end{minipage}\par

\par\addvspace{12pt}\noindent\begin{minipage}{\linewidth}
\SIcaption{Supplementary Table 8}{Ablation of ESG versus raw CIF atomic ordering on MP-20 (9,046 test crystals)}{tab-8}
{\fontsize{7.4}{10.0}\selectfont\renewcommand{\arraystretch}{1.12}\setlength{\tabcolsep}{1.5pt}\noindent\begin{tabular*}{\linewidth}{@{}l@{\extracolsep{\fill}}ccccr@{}}
\toprule
Ordering & \shortstack{Min val\\CE / PPL} & \shortstack{Greedy @1\\MR\%/RMSE} & \shortstack{Low-pert. @1\\MR\%/RMSE} & \shortstack{Selected @20\\MR\%/RMSE} & \shortstack{@20\\hits} \\
\midrule
ESG ordering & \textbf{1.298 / 3.66} & \textbf{60.90/0.0513} & \textbf{60.35/0.0539} & \textbf{80.27/0.0859} & \textbf{7,261} \\
Raw CIF (w/o ESG) & 1.487 / 4.43 & 58.73/0.0587 & 58.06/0.0649 & 79.31/0.0984 & 7,174 \\
ESG gain & $-$0.189 ($-$17.4\%) & +2.17pp/$-$12.6\% & +2.29pp/$-$16.9\% & +0.96pp/$-$12.7\% & +87 \\
\bottomrule
\end{tabular*}\par}
\SItabnote{Both runs use the 45.01~M \texttt{Lat\_Base} (26.68~M, epoch 189) + \texttt{Coord\_S} (18.33~M, 200 epochs, validation-selected epoch 200) combination with identical Niggli reduction, first-atom origin anchoring, 50\% periodic translation augmentation, and strict matching criteria (ASE 3.30.0, pymatgen 2026.10.24, $\mathrm{allow\_subset}=\mathrm{False}$, minimum distance 0.5~\AA); sampling settings follow Supplementary Table~2. The ESG and raw-CIF runs were evaluated on an NVIDIA L4 (PyTorch 2.14.1) and an RTX 5060 Ti (PyTorch 2.11.0+cu128), respectively (Supplementary Note~3.7).}
\end{minipage}\par

\par\addvspace{12pt}\noindent\begin{minipage}{\linewidth}
\SIcaption{Supplementary Table 9}{Stage-wise bottleneck attribution on 2,000 stratified MP-20 validation crystals (D0--D5)}{tab-9}
{\fontsize{7.5}{10.4}\selectfont\renewcommand{\arraystretch}{1.12}\setlength{\tabcolsep}{1.5pt}\noindent\begin{tabular*}{\linewidth}{@{}l@{\extracolsep{\fill}}cccccc@{}}
\toprule
Diagnostic probe & 1--5 (499) & 6--10 (616) & 11--15 (441) & 16--20 (444) & All (2,000) & RMSE \\
\midrule
D0 (predicted lattice, uniform) & 95.79 & 86.04 & 73.70 & 61.49 & 80.30 & 0.0771 \\
D1 (ground-truth lattice, uniform) & 99.40 & 96.27 & 85.94 & 77.93 & \textbf{90.70} (+10.40) & 0.0752 \\
\addlinespace[2pt]
D0 (predicted lattice, multi-scale) & 97.19 & 86.69 & 74.15 & 61.04 & 80.85 & 0.0725 \\
D1 (ground-truth lattice, multi-scale) & 99.40 & 96.27 & 85.71 & 77.70 & \textbf{90.60} (+9.75) & 0.0748 \\
\addlinespace[2pt]
D2 (predicted lattice + true coords) & 96.59 & 93.83 & 88.66 & 85.81 & 91.60 & 0.0151 \\
D3 (predicted lattice + 3-atom prefix) & 96.99 & 90.58 & 79.82 & 63.96 & 83.90 & 0.0854 \\
D5 (true lattice + 100-bin decode) & 100.00 & 99.51 & 99.55 & 100.00 & \textbf{99.75} & 0.0106 \\
\bottomrule
\end{tabular*}\par}
\SItabnote{Match rates (\%) on 2,000 atom-count-stratified MP-20 validation crystals ($K=20$ except single-shot reconstruction D5), holding the baseline 65.42~M coordinate decoder fixed at epoch 170. Probes D1, D2, D3, and D5 are diagnostic only and never used in test inference. Relative to matched D0 baselines, ground-truth lattices rescue 59.14\% (233/394, uniform) and 57.70\% (221/383, multi-scale) of failures (Supplementary Note~3.8).}
\end{minipage}\par

\par\addvspace{12pt}\noindent\begin{minipage}{\linewidth}
\SIcaption{Supplementary Table 10}{Five-run paired $2\times 2$ lattice-swap and SWA validation on the MP-20 test set (9,046 crystals)}{tab-10}
{\fontsize{7.3}{10.2}\selectfont\renewcommand{\arraystretch}{1.12}\setlength{\tabcolsep}{1.2pt}\noindent\begin{tabular*}{\linewidth}{@{}l@{\extracolsep{\fill}}cccccc@{}}
\toprule
Config (Lat $\times$ Coord) & \shortstack{Greedy @1\\MR\%/RMSE} & \shortstack{5-run MR@20\\mean$\pm$s.d.\%} & \shortstack{5-run RMSE@20\\mean$\pm$s.d.} & \shortstack{11--20 atoms\\MR@20 (\%)} & \shortstack{Common-hit\\RMSD $\Delta$} & \shortstack{SMACT-masked\\MR@20 (\%)} \\
\midrule
Orig + ep170 (65.42~M) & 61.32/0.0510 & 81.30$\pm$0.16 & 0.0802$\pm$0.0006 & 67.12$\pm$0.39 & Ref.\ 0.0667 & 74.52$\pm$0.15 \\
Orig + SWA (65.42~M) & 61.35/0.0497 & 81.70$\pm$0.12 & 0.0795$\pm$0.0007 & 67.85$\pm$0.10 & $-$2.88\% & 74.86$\pm$0.09 \\
Flow + ep170 (68.10~M) & 62.09/0.0491 & 81.90$\pm$0.21 & 0.0674$\pm$0.0010 & 69.29$\pm$0.41 & $-$17.38\% & 75.15$\pm$0.15 \\
\textbf{Flow + SWA (68.10~M)} & \textbf{62.26/0.0472} & \textbf{82.18$\pm$0.12} & \textbf{0.0669$\pm$0.0004} & \textbf{69.81$\pm$0.28} & \textbf{$-$18.75\%} & \textbf{75.38$\pm$0.13} \\
\bottomrule
\end{tabular*}\par}
\SItabnote{All four cells ran five independent strict $K=20$ passes on an identical RTX 5090 stack (PyTorch 2.11.0+cu128, ASE 3.26.0, pymatgen 2025.6.14) using pre-registered paired seeds (52M, 55M, 58M, 61M, 64M). Individual MR@20 runs: Orig+ep170 81.52/81.16/81.13/81.28/81.38\%; Orig+SWA 81.88/81.70/81.59/81.70/81.61\%; Flow+ep170 81.65/81.99/82.04/81.69/82.11\%; Flow+SWA (StageCrystal-Flow) 82.04/82.08/82.29/82.31/82.20\%. Two-sided paired $t$-tests (5-run / crystal-level): Flow+ep170 vs.\ Orig+ep170 $+0.60\pm0.32$ pp ($p=0.014$ / $p=0.011$); Flow+SWA vs.\ Orig+SWA $+0.49\pm0.22$ pp ($p=0.0078$ / $p=0.041$); Flow+SWA vs.\ Orig+ep170 $+0.89\pm0.24$ pp ($p=0.0012$ / $p=1.9\times10^{-4}$); $2\times 2$ interaction $I=-0.115\pm0.246$ pp ($p=0.354$). Common-hit RMSD compares $\sim$6,910--7,159 shared matches per run against Orig+ep170 ($p<10^{-5}$ for both Flow rows). SMACT-masked MR@20 restricts valid hits to the 8,245 SMACT-valid compositions while keeping denominator 9,046 (greedy MR@1: 56.18\%, 56.26\%, 56.95\%, 57.13\%). Per-run GPU generation time: Orig 102.7--103.3~s (lattice 7.48~s), Flow 99.6--100.3~s (lattice 4.44~s); CPU matching: Orig 110.7~s, Flow 131.7~s.}
\end{minipage}\par

\par\addvspace{12pt}\noindent\begin{minipage}{\linewidth}
\SIcaption{Supplementary Table 11}{Alternative first-stage lattice generators and dual-lattice complementarity case study (9,046 test crystals, strict $K=20$)}{tab-11}
{\fontsize{7.4}{10.4}\selectfont\renewcommand{\arraystretch}{1.12}\setlength{\tabcolsep}{1.5pt}\noindent\begin{tabular*}{\linewidth}{@{}l@{\extracolsep{\fill}}rccccc@{}}
\toprule
Configuration & \shortstack{Params\\(M)} & \shortstack{Greedy @1\\MR\%/RMSE} & \shortstack{6--10 atoms\\MR@20 (\%)} & \shortstack{11--20 atoms\\MR@20 (\%)} & \shortstack{All MR@20\\(\%)} & \shortstack{RMSE\\@20} \\
\midrule
\multicolumn{7}{l}{\textit{Single-model first-stage alternatives (paired with 3-checkpoint SWA coordinates)}} \\
StageCrystal-Flow (flagship v1) & 68.10 & 62.26/0.0472 & 87.89$^\dagger$ & 69.81$^\dagger$ & 82.18$\pm$0.12$^\dagger$ & 0.0669 \\
StageCrystal-Flow-S (Lean9) & 65.06 & 60.26/0.0475 & 88.86 & 68.31 & 81.84 & 0.0687 \\
DualHead (shared enc., flow head) & 65.22 & \textbf{62.98/0.0498} & 86.84 & 70.17 & 81.63 & 0.0670 \\
DualHead (shared enc., 10+10) & 65.22 & --- & 87.46 & 69.11 & 81.49 & 0.0691 \\
\addlinespace[2pt]
\multicolumn{7}{l}{\textit{Modular dual-lattice complementarity case (marked with asterisk in Table~1)}} \\
StageCrystal-Hybrid (10+10, ep170) & 94.78 & --- & 90.67 & 70.06 & 83.42 & 0.0741 \\
StageCrystal-Hybrid (10+10, SWA) & 94.78 & --- & 90.81 & 70.50 & 83.64 & 0.0715 \\
\bottomrule
\end{tabular*}\par}
\SItabnote{Evaluated on the identical RTX 5090 stack at strict $K=20$. $^\dagger$Five-run paired mean for flagship StageCrystal-Flow (seed-52M single run: 82.04\%, RMSE 0.0665, 6--10 atoms 88.11\%, 11--20 atoms 69.70\%); other variants report matched seed-52M single runs. Validation-only note: \texttt{Lat\_MDN} (65.66~M) attained $81.47\%\pm0.36\%$ 3-seed validation MR@20 (vs.\ $81.28\%\pm0.20\%$ baseline) and was not promoted to testing. StageCrystal-Hybrid (SWA) matches 7,566/9,046 test crystals (SMACT-masked 76.69\%; paired McNemar $p=6.47\times10^{-9}$ vs.\ Flow+SWA), quantifying the complementarity space between the two lattice generators (Supplementary Note~3.8).}
\end{minipage}\par

\par\addvspace{12pt}\noindent\begin{minipage}{\linewidth}
\SIcaption{Supplementary Table 12}{Training hyperparameters and schedules}{tab-12}
{\SItablefont\setlength{\tabcolsep}{2.5pt}\noindent\begin{tabular*}{\linewidth}{@{}l@{\extracolsep{\fill}}rrrrrc@{}}
\toprule
Task and module & Init. LR & Warmup & Weight decay & Grad. clip & Epochs & Checkpoint \\
\midrule
CSP lattice (L1-FiLM/no-FiLM) & $3\times10^{-4}$ & 5\% & 0.02 & 1 & 200 & Best val L1 \\
CSP lattice ($\mathrm{SPD}(3)$ flow) & $3\times10^{-4}$ & 5\% & 0.05 & 1 & 70 & Best val shape$^*$ \\
CSP coordinate & $3\times10^{-4}$ & 5\% & 0.02 & 1 & 200 & Best val MR@20$^\dagger$ \\
Band-gap composition & $10^{-3}$ & 0 & $10^{-4}$ & 1 & 500 & Final epoch \\
Band-gap lattice & $10^{-3}$ & 0 & $10^{-5}$ & 1 & 200 & Final epoch \\
Band-gap coordinate & $10^{-3}$ & 0 & $10^{-3}$ & 5 & 300 & Final epoch \\
\bottomrule
\end{tabular*}\par}
\SItabnote{All modules use AdamW with cosine annealing, batch size 64, random seed 2025, and training dropout 0.1 (except 0.15 for the $\mathrm{SPD}(3)$ flow lattice module). MP-20 CSP modules apply weight decay exclusively to non-embedding 2D weights, and the coordinate module uses periodic adjacent-bin label smoothing plus 50\% periodic translation augmentation (Supplementary Note~2.4). $^*$Post-warmup step EMA (decay 0.997); epoch 30 selected via validation cell-shape coverage proxy. $^\dagger$Baseline CSP uses single checkpoint epoch 170; StageCrystal-Flow averages saved epochs 100, 140, and 170 via FP64 SWA. Band-gap ablations reuse identical epochs and hyperparameters.}
\end{minipage}\par

\clearpage
\SIpart{si-figures}{Supplementary Figures}

\par\addvspace{6pt}\noindent\includegraphics[width=\linewidth]{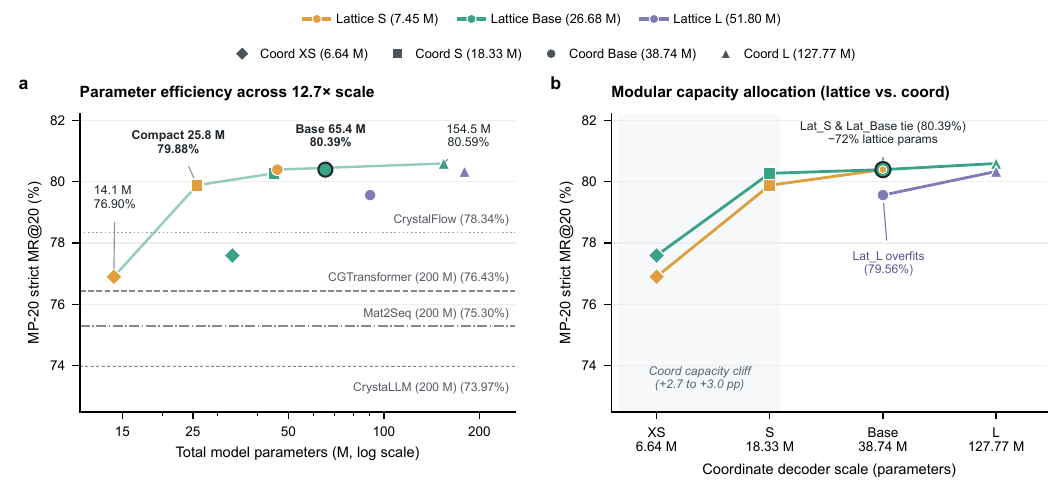}
\pdfbookmark[1]{Supplementary Fig. 1 MP-20 parameter scaling and modular capacity allocation}{fig-1}
\par\smallskip{\footnotesize\noindent\textbf{Supplementary Fig. 1\quad Parameter scaling across a 12.7-fold size span and modular capacity allocation on MP-20.} \textbf{a}, Strict test MR@20 (9,046 targets) versus total parameter count (log scale) for all nine module combinations (14.09--179.57~M) evaluated on an identical environment. Colors indicate lattice encoder size, marker shapes indicate coordinate decoder size, the cyan curve traces the parameter-efficiency Pareto frontier, and horizontal dashed lines show reported MP-20 MR@20 baselines: CrystalFlow (78.34\%)\cite{crystflow} and 200~M autoregressive models CGTransformer (76.43\%)\cite{cg}, Mat2Seq (75.30\%)\cite{mat2}, and CrystaLLM (73.97\%)\cite{crystallm}. \textbf{b}, Capacity breakdown across coordinate and lattice sizes: shrinking the lattice encoder from 26.68~M to 7.45~M matches the baseline identically (80.39\%), whereas expanding it to 51.80~M mildly degrades MR@20; the capacity knee occurs between 6.64~M and 18.33~M in the coordinate decoder (shaded region, 2.68--2.98 percentage-point jump), plateauing around 80\% above 18.33~M (Supplementary Note~3.6 and Supplementary Table~5).\par}

\clearpage
\par\addvspace{6pt}\noindent\includegraphics[width=\linewidth]{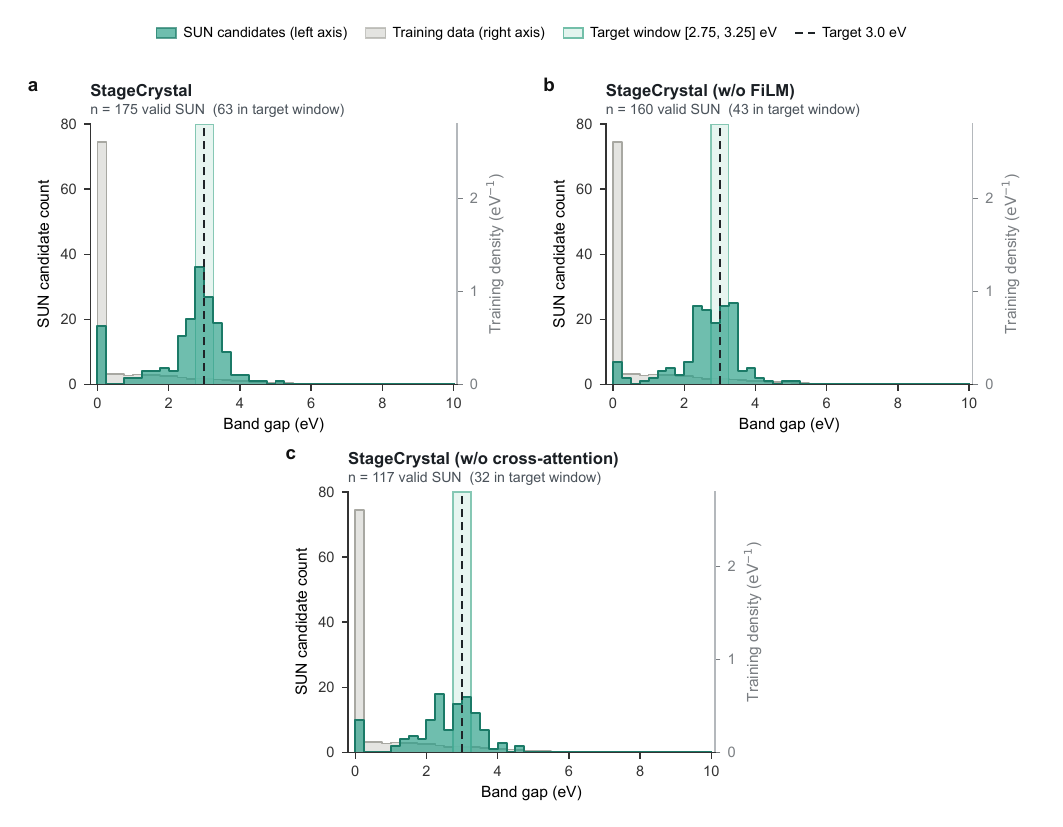}
\pdfbookmark[1]{Supplementary Fig. 2 Band-gap count distributions for the three model variants}{fig-2}
\par\smallskip{\footnotesize\noindent\textbf{Supplementary Fig. 2\quad Band-gap count distributions of SUN candidates across the three StageCrystal variants.} \textbf{a--c}, Valid SUN candidate counts per 0.25~eV bin on a shared left axis (0--80 range; total valid SUN counts $n=175$, $160$, and $117$, with $63$, $43$, and $32$ inside the target window, respectively), overlaid with the probability density of the 38,950 Alex-MP-20 training band-gap labels on the right axis. Dashed vertical lines mark 3.0~eV and shaded bands mark $[2.75,3.25]$~eV. Multi-window target hit bars appear in Fig.~4b and counts are listed in Supplementary Table~7.\par}
\end{document}